%% file: main.tex
\pdfoutput=1
\documentclass[journal]{IEEEtran}

\usepackage[utf8]{inputenc}
\usepackage[T1]{fontenc}
\usepackage{cite}
\usepackage{amsmath,amssymb,amsfonts}
\usepackage{bm}
\usepackage{graphicx}
\usepackage{booktabs}
\usepackage{multirow}
\usepackage{tabularx}
\usepackage{array}
\usepackage{xcolor}
\usepackage{url}
\usepackage{microtype}
\usepackage{balance}
\usepackage[hidelinks]{hyperref}

\graphicspath{{./}{figures/}}

\AtBeginDocument{%
  \setlength{\abovedisplayskip}{4.0pt plus 1.0pt minus 1.0pt}%
  \setlength{\belowdisplayskip}{4.0pt plus 1.0pt minus 1.0pt}%
  \setlength{\abovedisplayshortskip}{2.5pt plus 1.0pt minus 1.0pt}%
  \setlength{\belowdisplayshortskip}{2.5pt plus 1.0pt minus 1.0pt}%
}

\hypersetup{
  pdftitle={Algorithm--Architecture--Front-End Co-Design for Streaming Keyword Spotting and Barge-In on Non-Cacheable-Memory IoT Microcontrollers},
  pdfauthor={Yanbo Li},
  pdfsubject={IEEE/ACM Transactions on Audio, Speech, and Language Processing},
  pdfkeywords={Acoustic echo cancellation, ARM Cortex-M33, edge intelligence, keyword spotting, knowledge distillation, microcontroller memory optimization}
}

\newtheorem{lemma}{Lemma}
\newtheorem{proposition}{Proposition}

\DeclareMathOperator{\softplus}{softplus}
\DeclareMathOperator{\clip}{clip}
\DeclareMathOperator{\BCE}{BCE}
\DeclareMathOperator{\ERLE}{ERLE}
\DeclareMathOperator{\VAD}{VAD}
\DeclareMathOperator{\RTF}{RTF}

\begin{document}

\title{Algorithm--Architecture--Front-End Co-Design for Streaming Keyword Spotting and Barge-In on Non-Cacheable-Memory IoT Microcontrollers}

\author{Yanbo~Li
\thanks{Manuscript submitted to IEEE/ACM Transactions on Audio, Speech, and Language Processing in 2026.}%
\thanks{Yanbo Li is an Independent Researcher (e-mail: leevimboom@gmail.com).}%
\thanks{Conflict-of-interest and patent disclosure: The author is sole inventor on four pending patent applications covering cloud dialogue safety gating and semantic toy-state management; their independent claims do not overlap with the on-device keyword spotting distillation, microcontroller ring-buffer architecture, or acoustic front-end decoupling reported here.}}

\markboth{PREPRINT SUBMITTED TO IEEE/ACM TRANS. AUDIO, SPEECH, LANG. PROCESS., 2026}%
{LI: ALGORITHM--ARCHITECTURE--FRONT-END CO-DESIGN FOR STREAMING KWS ON IOT MCUS}

\maketitle

\begin{abstract}
Continuous streaming keyword spotting (KWS) and full-duplex barge-in on IoT microcontrollers remain challenging despite strong offline accuracy when long-context models spill into non-cacheable external PSRAM inside sealed enclosures. To resolve cross-layer latency and echo bottlenecks without a neural processing unit (NPU), we present a tri-layer algorithm--architecture--front-end co-design evaluated across public benchmarks, three ARM Cortex-M33 BK7258 boards in two enclosures, and bit-exact Cortex-M33 QEMU emulation. We combine causal eight-frame block-max binary Kullback--Leibler distillation with negative clamping (12.5$\to$100~Hz, 40K multiscale temporal convolution), a bitmasked ring with ARMv8-M INT8 SIMD packing state into SRAM (weights in XIP Flash), and state-gated raw-mic routing isolating standby KWS from nonlinear echo cancellation, bounded gain control, and full per-turn state reset. Experimental results show causal INT8 quantization-aware training (3.83~MMAC/s) leads 5.43--21.02$\times$-heavier causal baselines on Google Speech Commands~v2 Official~11K (94.27\%) while trading 0.40~pp on balanced GSC-12 (94.72\%) and 2.33~pp at 0~dB (70.94\%), achieves 17.44\% per-keyword false rejection at 1.0~FA/h/kw under causal \texttt{MA(7)} (41.10\% raw / 40.03\% \texttt{MA(7)} at 10-head 0.10~FA/h/kw), and attains 1.57~FA/h across 354 human speakers. On Cortex-M33 QEMU, INT8 SIMD cuts instructions 4.13-fold (QEMU-estimated 3.13~cycles/MAC, 0.50~ms/20~ms at $\mathrm{CPI}=1.2$) in 22.74~KiB SRAM with zero KWS state-cache PSRAM traffic; live boards run overflow-free under lightweight AP (3.024~h, 23 boots, $<$1.00~ovf/h, RTF~0.696--0.730) and heavy WebRTC+Silero AP (1,153 steady / 1,489 cumulative 20~ms packets, RTF~0.900), and Stage~B QEMU gain reset reaches 48.02~dB echo cancellation. These invariants enable reproducible voice interaction on non-NPU microcontrollers.
\end{abstract}


\input{sections/sec1_intro}
\input{sections/sec2_related}
\input{sections/sec3_system_model}
\input{sections/sec4_codesign}
\input{sections/sec5_setup}

\IfFileExists{sections/sec6_results.tex}{\input{sections/sec6_results}}{}
\IfFileExists{sections/sec7_discussion.tex}{\input{sections/sec7_discussion}}{}
\IfFileExists{sections/sec8_conclusion.tex}{\input{sections/sec8_conclusion}}{}

\balance
\begingroup\emergencystretch=1em
\bibliographystyle{IEEEtran}
\bibliography{references}
\endgroup

\begin{IEEEbiographynophoto}{Yanbo Li}
is an independent researcher working on embedded speech systems, microcontroller neural inference, and acoustic front-end processing for IoT devices.
\end{IEEEbiographynophoto}

\end{document}

%% file: sections/sec1_intro.tex
\section{Introduction}\label{sec:intro}

\IEEEPARstart{L}{ine-powered} voice IoT terminals (smart-home hubs, companions, intercoms) rely on streaming keyword spotting (KWS) for wake-up and full-duplex barge-in during playback~\cite{chen2014kws,zhang2017helloedge,cioflan2026iotj}. Cost-constrained designs pack Wi-Fi/BLE, TLS, codecs, voice activity detection (VAD), and KWS onto one ARM Cortex-M33 microcontroller (MCU) without an NPU, leaving 53.69--59.95~KiB of free SRAM while sealed miniature shells place speaker and microphone centimeters apart.

Prior work optimizes these layers separately: KWS models cut MACs assuming cache-resident memory and clean speech~\cite{hou2022mdtc,wang2023wekws}; TinyML compilers shrink peak SRAM without modeling non-cacheable PSRAM traffic on long-context 1D dilated networks~\cite{lin2020mcunet,david2021tflm,burrello2021dory,macialillo2024iotj}; and serial acoustic chains (\texttt{HPF$\to$NS$\to$AEC$\to$AGC})~\cite{webrtc_apm,cutler2024aec} force standby KWS and ASR/VAD through one front end~\cite{iwamoto2022artifacts,gao2020gaininvariant,cornell2023iaec}.

On commercial BK7258 Cortex-M33F silicon (480~MHz, 8~MB QSPI PSRAM), isolated tuning triggers a cross-layer failure chain: utterance pooling permits prefix shortcuts (14/14 truncated clips unchanged), naive 12.5$\to$100~Hz distillation leaks future context or copies teacher false alarms (429 events / 2.767~h), and extending multiscale depthwise temporal convolution (MDTC) context to 3.785~s (3.8112~MMAC/s) spills its 48,964~B \texttt{float32} state into non-cacheable PSRAM (\texttt{MAIR=0x44}), where strided \texttt{memmove} drives 150,528~B/fr and pushes $\RTF$ to 1.124 (138 overflows). Concurrently, sealed cavities swing gain $48.5\times$ across 100--1000~Hz (peak 8.93 at 890.6~Hz, $\bar{\gamma}^2_{\text{eff}}=0.772$), capping linear ERLE at 6.42~dB; serial WebRTC NS attenuates quiet wake words ($-7.79$~dB in 3--7~kHz), unbounded AGC2 clips echo at 32,768 (Silero VAD 0.997868), and cross-turn AGC2 carryover cuts ERLE by 8.84~dB.

\begin{figure*}[!t]
  \centering
  \includegraphics[width=0.62\textwidth]{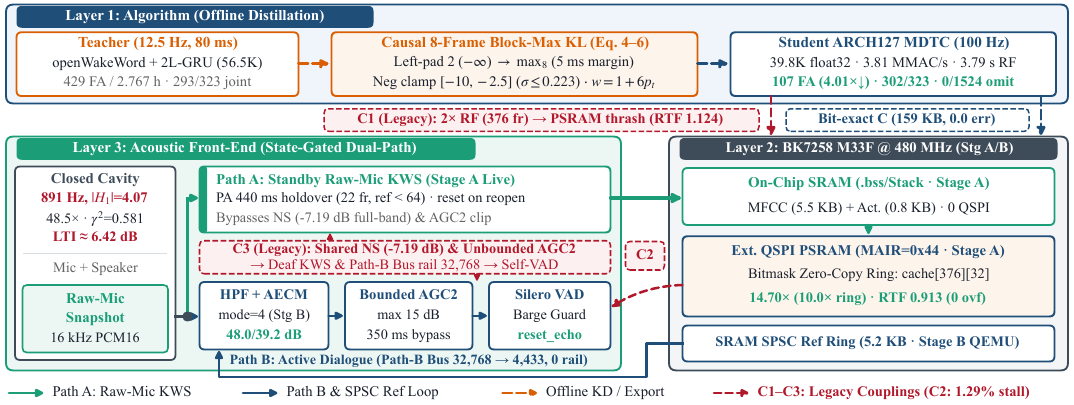}
  \caption{Tri-layer co-design across Stage~A live BK7258 silicon (three units, two shells) and Stage~B Cortex-M33 QEMU: causal 8-frame block-max KD (Layer~1), bitmasked ring and \texttt{\_\_SMLAD} INT8 SRAM residency (Layer~2), and dual-path raw-mic routing with AECM4 and echo+AGC2 reset (Layer~3).}
  \label{fig:arch}
\end{figure*}

We establish four cross-layer invariants on a non-NPU MCU (Fig.~\ref{fig:arch}):
\begin{enumerate}
  \item \emph{Causal block-max KD, INT8 QAT, and plateau decoding:} Logit-space \texttt{softplus} completion and 8-frame block-max binary KL distillation guarantee zero lookahead with an 80-sample (5~ms) margin (Lemma~\ref{thm:causal}). On 3-seed GSC~v2, 100~Hz \texttt{ARCH127-INT8-QAT} (3.83~MMAC/s, 11.75~KiB cache) leads 5.43--21.02$\times$-heavier causal baselines on Official~11K (94.27\%) while trading 0.40~pp on GSC-12 (94.72\%) and 2.33~pp at 0~dB (70.94\%); causal \texttt{MA(7)} hits 17.44\% per-kw FRR@1.0~FA/h/kw (40.03\% at 10-head 0.10~FA/h/kw) and 1.57~FA/h across 354 speakers ($p=3.11\times 10^{-15}$).
  \item \emph{Non-cacheable ring model and INT8 SRAM residency:} A width-invariant bitmasked ring cuts PSRAM traffic $10.00\times$/$14.70\times$/$34.03\times$ at 0.0 bit-exact \texttt{float32} parity. In M33 QEMU, \texttt{\_\_SMLAD} INT8 cuts instructions $4.13\times$ (3.13~c/M, 0.50~ms/20~ms est., $\mathrm{CPI}=1.2$) in 22.74~KiB SRAM (Flash weights), yielding 0~B/fr KWS state PSRAM and a 69.1--73.0\% datasheet dynamic proxy cut.
  \item \emph{Coherence ceiling, dual-path front end, and AGC2 reset:} OOS FIR (4.49/4.40~dB; 4.03~dB unpadded) and 5-fold CV (4.81/4.70~dB) confirm the 6.42~dB Welch LTI ceiling. Dual-path raw-mic routing, AECM4, bounded AGC2, SRAM SPSC ring, floor guard, and echo+AGC2 reset lift Stage~B QEMU ERLE from 4.68~dB MDF to 48.02~dB, resolve the 39.18~dB drop with 0.0000~dB residual via one-line AGC2 reset, and remove clipping (32,768$\to$4,433).
  \item \emph{Stratified three-board silicon and open kit:} Three BK7258 units run overflow-free across light AP (Units~A/B2: 23 boots, 544,246 20~ms packets $=3.024$~h, $<1.00$~ovf/h, $\RTF$ 0.696--0.730) and heavy AP (Unit~G1: 1,153 steady / 1,489 cum.\ packets, $\RTF$ 0.900), logging 29 live wakes alongside 7 Stage~B scenarios and \texttt{repro\_kit/verify\_all.py}.
\end{enumerate}

Sections~\ref{sec:related}--\ref{sec:setup} cover related work, system model, methodology, and setup; Sections~VI--VIII give results, discussion, and conclusions.

%% file: sections/sec2_related.tex
\section{Related Work}\label{sec:related}

\emph{Streaming KWS, Weak Alignment, and Causal Distillation:} Compact KWS progressed from DNNs~\cite{chen2014kws} and DS-CNN~\cite{zhang2017helloedge} to TC-ResNet~\cite{choi2019tcresnet} and BC-ResNet~\cite{kim2021bcresnet}. Non-causal models score well on 1~s clips~\cite{warden2018speechcommands}, yet streaming exposes lookahead penalties and large 2D activation caches~\cite{rybakov2020streaming}. Causal 1D dilated architectures (Hey Snips~\cite{coucke2019heysnips}, MDTC~\cite{hou2022mdtc}, WeKws~\cite{wang2023wekws}) pair with max-pooling losses to drop forced alignment~\cite{sun2016maxpooling,park2020smoothedmaxpool}. Cross-rate distillation~\cite{hinton2015distilling} still suffers emission shift~\cite{shim2023streamingkd}. Recent CTRD~\cite{zhang2026ctrd} mitigates causality mismatch but does not prove 8:1 right-edge containment or curb out-of-domain human FAs~\cite{zhang2021speechocean762,shi2021aishell3}.

\emph{MCU Memory Walls, Caching, and Numerical Parity:} Cortex-M TinyML builds on CMSIS-NN~\cite{lai2018cmsisnn}, TFLM~\cite{david2021tflm}, MCUNet~\cite{lin2020mcunet}, and StreamNet~\cite{zheng2023streamnet}, alongside Flash/SRAM latency profiling~\cite{macialillo2024iotj} and on-device KWS adaptation~\cite{cioflan2026iotj}. Wireless stacks exhaust on-chip SRAM. Off-chip QSPI PSRAM traffic then dominates latency, motivating DMA tiling (DORY~\cite{burrello2021dory}). Fast WaveNet~\cite{paine2016fastwavenet} introduced $O(1)$-step FIFO caching, yet channel-major \texttt{memmove} scales non-cacheable PSRAM traffic exponentially with dilation depth, while IEEE~754-2019~\cite{ieee754_2019} FMA contraction breaks cross-platform parity~\cite{monniaux2008floatingpoint}.

\emph{Acoustic Front-End Degradation and Barge-In:} Embedded voice stacks pair WebRTC APM~\cite{webrtc_apm} with Silero VAD~\cite{silerovad2024}, yet perceptual enhancement often harms recognition: nonlinear artifacts elevate ASR errors~\cite{iwamoto2022artifacts}, denoising degrades WER across 40/40 setups~\cite{chondhekar2025denoising}, and $\pm 12$~dB gain swings raise KWS FRR by 34.3\%~\cite{gao2020gaininvariant}, motivating raw/enhanced switching~\cite{sato2022switch}. Under miniature-shell playback~\cite{lopatka2021playbackkws}, neural iAEC~\cite{cornell2023iaec} exceeds M33 budgets, while AEC benchmarks~\cite{cutler2024aec,ivry2021aec} expose sharp ERLE--double-talk trade-offs.

\emph{Research Gap:} No prior work jointly unites provably causal 8:1 distillation with plateau smoothing, non-cacheable 1D ring and INT8 SRAM residency analysis, and closed-cavity dual-path decoupling with stateful gain reset on one non-NPU Cortex-M33.

%% file: sections/sec3_system_model.tex
\section{System Model and Cross-Layer Formulation}\label{sec:system}

\subsection{MCU Execution and Non-Cacheable Memory Model}\label{sec:sys_hw}

We target single-chip ARM Cortex-M33F IoT audio SoCs (Beken BK7258, $f_{\text{CPU}}=480$~MHz, \texttt{fpv5-sp-d16}, ARMv8-M DSP SIMD, no NPU) across two sealed shells ($\varnothing$140~mm Gen-1, $\varnothing$100~mm compact) concurrently running Wi-Fi/BLE, TLS, codecs, audio processing~\cite{webrtc_apm}, neural VAD~\cite{silerovad2024}, and 7-head KWS. Stacks leave $S_{\text{avail}}=53.69\text{--}59.95$~KiB free SRAM (54,976~B conservative; 61,392~B standby peak). A 48,964~B \texttt{float32} KWS context (59.13~KiB with MFCC and SPSC queues) spills into external 8~MB QSPI PSRAM mapped as MPU \texttt{MAIR=0x44} (Non-Cacheable Normal Memory), where scattered 4~B loads lack coalescing and contend with APM callbacks~\cite{burrello2021dory,macialillo2024iotj}; fitting working RAM inside $S_{\text{avail}}$ restores zero-wait-state SRAM residency. Audio arrives as 16~kHz PCM16 packets ($D_{\text{pkt}}=20$~ms, 320 samples, 50~pkt/s), each carrying two 100~Hz (10~ms) KWS frames and two 10~ms APM subframes into an RTOS ring of $B_{\text{fifo}}=80$ packets (1,600~ms). Throughout, Stage~A live counters report 20~ms packets (50~pkt/s), while neural inference and caches count 100~Hz frames. With $\RTF \triangleq \bar{T}_{\text{pkt}}/D_{\text{pkt}}$, zero-drop operation requires $\RTF < 1$ with preemption spikes absorbed by $B_{\text{fifo}}$.

\subsection{Closed-Cavity States and Joint Feasibility}\label{sec:sys_formulation}

Centimeter-scale speaker--mic coupling inside sealed shells creates sharp resonances, negative signal-to-echo ratios (to $-19.4$~dB), and micro-speaker nonlinearity~\cite{lopatka2021playbackkws,cutler2024aec}. Driven by playback reference peak $R_n=\max_i|r_n[i]|$, the device switches across \textbf{S1} (standby, $R_n<64$, KWS active), \textbf{S2} (quiet capture), \textbf{S3} (single-talk playback, zero self-VAD), and \textbf{S4} (double-talk barge-in). Let $\theta$ denote weights, precision, and thresholds, $\mathcal{L}$ denote cache layout and SIMD kernels, and $\pi_{\text{FE}}$ denote state-gated routing and reset policy. Co-design solves:
\begin{equation}\label{eq:joint}
\begin{aligned}
  \min_{\theta,\mathcal{L},\pi_{\text{FE}}}\;\; & \mathcal{R}_{\text{KWS}}(\theta,\pi_{\text{FE}}) + \alpha\,\mathcal{R}_{\text{barge}}(\pi_{\text{FE}}) \\
  \text{s.t.}\;\; & \bar{T}_{\text{pkt}}(\theta,\mathcal{L},\pi_{\text{FE}}) < D_{\text{pkt}},\; T_{\text{pkt}}^{\max} \le B_{\text{fifo}} D_{\text{pkt}},\; Q_{\text{ovf}} = 0, \\
  & M_{\text{SRAM}}(\mathcal{L},\pi_{\text{FE}}) \le S_{\text{avail}},\; \mathrm{Err}_{\text{M33}}(\theta,\mathcal{L}) \le \epsilon_{\text{par}},
\end{aligned}
\end{equation}
where $\mathcal{R}_{\text{KWS}}$ and $\mathcal{R}_{\text{barge}}$ are KWS and barge-in risks ($\alpha>0$), $Q_{\text{ovf}}$ is overflow count, and $\epsilon_{\text{par}}=10^{-4}$ bounds bit-exact \texttt{float32} M33 parity (zero flips). Queueing absorbs 40--55~ms preemption spikes with $Q_{\text{ovf}}=0$ whenever $\RTF<1$. Three couplings make~\eqref{eq:joint} non-separable:

\begin{proposition}[Algorithm$\to$Architecture]\label{prop:algo_arch}
Extending causal TCN context across $S$ stacks of $R$ dilated layers curbs prefix shortcuts at low MAC cost, yet channel-major caching in non-cacheable PSRAM scales traffic as $\Theta(e C S \cdot 2^R)$, violating $\bar{T}_{\text{pkt}}<D_{\text{pkt}}$ unless $\mathcal{L}$ removes dilation scaling or fits state in SRAM.
\end{proposition}

\begin{proposition}[Architecture$\to$Front-End]\label{prop:arch_fe}
Uncoalesced KWS PSRAM traffic contends with concurrent APM callbacks on the shared bus, requiring burst-aligned rings or SRAM-resident quantized state $M_{\text{SRAM}}(\mathcal{L},\pi_{\text{FE}}) \le S_{\text{avail}}$.
\end{proposition}

\begin{proposition}[Front-End$\to$Algorithm/Architecture]\label{prop:fe_algo}
One serial enhancement chain couples S1 KWS accuracy to S3/S4 echo control, inducing NS wake attenuation, unbounded AGC2 echo clipping, cross-turn gain carryover, and playback spikes in $T_{\text{pkt}}^{\max}$.
\end{proposition}

%% file: sections/sec4_codesign.tex
\section{Proposed Tri-Layer Co-Design Methodology}\label{sec:method}

\subsection{Algorithm Layer: Causal Block-Max Distillation and Smoothing}\label{sec:method_kd}

\subsubsection{Student and Teacher Streaming Architectures}
\texttt{ARCH127} adapts causal WeKws MDTC~\cite{hou2022mdtc,wang2023wekws} with $S=3$ stacks of $R=5$ dilated blocks ($B=1+SR=16$, dilations $[1,\{1,2,4,8,16\}^{\times 3}]$, $C=32$, $K=5$, multiscale sum at $i\in\{5,10,15\}$), doubling \texttt{ARCH121}'s history from 184 frames (1.865~s, 32,935 weights) to $L_{\text{tot}}=\sum_{i=0}^{15}4d_i=376$ frames (3.785~s) on 80-dim Kaldi log-Mel/MFCC features (16~kHz, $\mathrm{win}_s=400$, $\mathrm{hop}_s=160$, 100~Hz, 512-pt FFT, pre-emphasis 0.97, train CMVN). BatchNorm folding yields \textbf{39,847} weights (159,388~B \texttt{float32}; 38,112~MACs/fr $=3.8112$~MMAC/s; 48,128~B cache; 48,964~B context) for 7-head firmware, \textbf{40,012} for GSC-12 (3.827~MMAC/s), and 39,946 for 10-head \texttt{M3}. Two causal 12.5~Hz ($\mathrm{win}_t=\mathrm{hop}_t=1280$, 80~ms) teachers supervise training: a 56,519-param $\mathrm{GRU}(96\to 64)$ over frozen openWakeWord embeddings~\cite{scripka2024openwakeword} (Track~2) and a 583.3K ResNet2D+GRU (Track~1A).

\subsubsection{Completion Supervision and Causal 8-Frame Pooling}
Utterance-level pooling allowed prefix shortcuts (14/14 truncated clips unchanged in \texttt{Base-122}), while probability truncation vanished gradients below $10^{-8}$ in 12/40 windows. Given right frame edge $e_t=t\cdot\mathrm{hop}+\mathrm{win}$, word-end bounds $[\mathrm{lo},\mathrm{hi}]$, label $y\in\{-1,0,\dots,H-1\}$, and valid frames $\mathcal{V}$, we partition each head $h$ into a 300~ms (4,800-sample) positive tail, early/non-target negatives, and an ignored zone:
\begin{equation}\label{eq:masks}
\begin{aligned}
  \mathcal{M}^+_h &= \{t\in\mathcal{V} : e_t\in[\mathrm{hi},\mathrm{hi}+4800]\}\;(h=y), \\
  \mathcal{M}^-_h &= \{t\in\mathcal{V} : (h=y \land e_t\le\mathrm{lo}) \lor h\neq y \lor y=-1\}, \\
  \mathcal{M}^{\text{ign}}_h &= \{t\in\mathcal{V} : e_t\in(\mathrm{lo},\,\mathrm{hi})\}.
\end{aligned}
\end{equation}
Logit-space max-pooling~\cite{sun2016maxpooling,park2020smoothedmaxpool} via $\softplus(u)=\ln(1+e^u)$ eliminated saturation (12/40$\to$0/40 zero-gradient windows):
\begin{equation}\label{eq:lhard}
\begin{aligned}
  \mathcal{L}_{\text{hard}} = \frac{1}{H}\sum_{h=0}^{H-1}\Bigl(
    &\mathbb{I}[\mathcal{M}^+_h\!\neq\!\emptyset]\,\softplus\!\bigl(-\!\max_{t\in\mathcal{M}^+_h} z_{t,h}\bigr) \\
    &+\mathbb{I}[\mathcal{M}^-_h\!\neq\!\emptyset]\,\softplus\!\bigl(\max_{t\in\mathcal{M}^-_h} z_{t,h}\bigr)\Bigr).
\end{aligned}
\end{equation}
Bridging the 8:1 rate gap without lookahead~\cite{hinton2015distilling,shim2023streamingkd,zhang2026ctrd}, we left-pad student logits $z^{(s)}\in\mathbb{R}^{T_s\times H}$ with two $-\infty$ frames ($z^{(s)}_{m,h}=-\infty$ for $m<0$, right-padding if $T_s+2<8T_t$) and max-pool 8-frame blocks:
\begin{equation}\label{eq:blockmax}
  z^{(s,\text{blk})}_{k,h} = \max_{m \in \{8k-2,\dots,8k+5\}} z^{(s)}_{m,h}.
\end{equation}

\begin{lemma}[Strict Causal Sample-Edge Containment]\label{thm:causal}
Assume a causal teacher where frame $k\ge 0$ depends only on samples $[0, e^{(t)}_k]$ with $(\mathrm{win}_t,\mathrm{hop}_t)=(1280,1280)$, and student geometry $(\mathrm{win}_s,\mathrm{hop}_s)=(400,160)$ at 16~kHz. Every non-padded student frame $m\in\{8k-2,\dots,8k+5\}\cap\mathbb{Z}_{\ge 0}$ in~\eqref{eq:blockmax} satisfies $e^{(s)}_m \le e^{(t)}_k - 80$ (5~ms safety margin, zero future leakage beyond block $k$), while for $k\ge 1$ its earliest frame starts at $e^{(s)}_{8k-2}=e^{(t)}_{k-1}+80$.
\end{lemma}

Because $e^{(s)}_m=400+160m$ increases with $m$ while $e^{(t)}_k=1280(k+1)$, the 2-frame $-\infty$ left pad offsets the 880-sample window difference so the last frame in block $k$ ends at $1280k+1200=e^{(t)}_k-80$, preserving zero lookahead (algebraic proof and 10,000-frame check in Supp.\ Sec.~S-I).

\subsubsection{Negative Clamping, Asymmetric KL, and Causal Plateau Decoding}
\begin{figure*}[!t]
  \centering
  \includegraphics[width=0.58\textwidth]{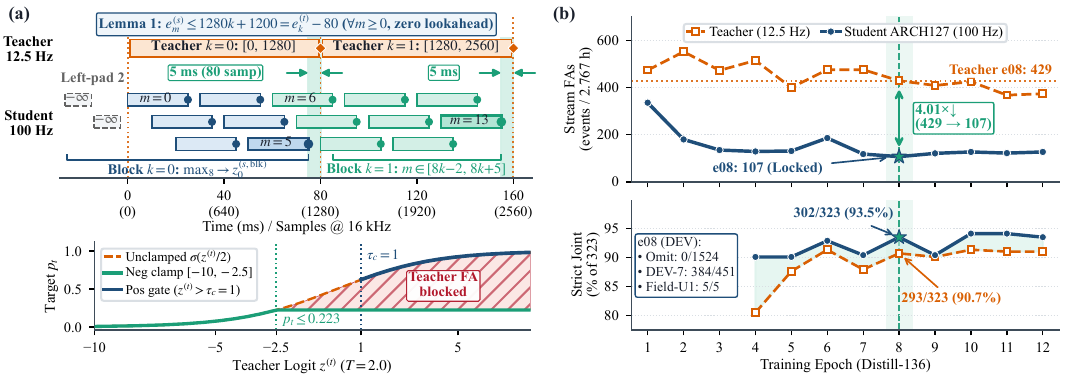}
  \caption{Causal 8-frame block-max KD. (a) Lemma~\ref{thm:causal} sample-edge alignment ($e^{(s)}_m\le e^{(t)}_k-80$, 5~ms margin) and negative clamping ($p_t\le 0.223$). (b) 12-epoch trajectory: \texttt{Distill-136} cut DEV FAs $4.01\times$ vs.\ teacher (107 vs.\ 429 / 2.767~h) with 302/323 strict hits and 0/1,524 omissions.}
  \label{fig:kd}
\end{figure*}

To block teacher false alarms (429 events / 2.767~h), we gate positive KD on teacher confidence ($\tau_c=1.0$) and clamp negative teacher logits to $[-10.0,-2.5]$ on teacher masks $(\mathcal{M}^+_p,\mathcal{M}^-_p)$:
\begin{equation}\label{eq:clamp}
\begin{aligned}
  \mathcal{A}_{k,h} &= \mathcal{M}^-_{p,k,h} \lor \Bigl(\mathcal{M}^+_{p,k,h} \land \mathbb{I}\bigl[\max_{j\in\mathcal{M}^+_{p,h}} z^{(t)}_{j,h} > \tau_c\bigr]\Bigr), \\
  \tilde{z}^{(t)}_{k,h} &= \begin{cases}
    \clip(z^{(t)}_{k,h}, -10.0, -2.5), & (k,h)\in \mathcal{M}^-_p, \\
    \clip(z^{(t)}_{k,h}, -10.0, 10.0), & \text{otherwise}.
  \end{cases}
\end{aligned}
\end{equation}
At $T=2.0$, clamping caps soft negative targets at $p_t=\sigma(\tilde{z}^{(t)}_{k,h}/T)\le 0.223$ while preserving hard-negative ranking below $-2.5$. With $w(p_t)=1+6p_t$ and $\Delta_{k,h}\triangleq T^2[\BCE(z^{(s,\text{blk})}_{k,h}/T,p_t)-\BCE(\tilde{z}^{(t)}_{k,h}/T,p_t)]$:
\begin{equation}\label{eq:kd_total}
  \mathcal{L}_{\text{KD}} = \frac{\sum_{k,h} \mathcal{A}_{k,h}\, w(p_t)\, \Delta_{k,h}}{\max(1, \sum_{k,h}\mathcal{A}_{k,h})},\;\;
  \mathcal{L}_{\text{student}} = \mathcal{L}_{\text{hard}} + \lambda_{\text{KD}}\,\mathcal{L}_{\text{KD}},
\end{equation}
locked at $T=2.0$, $\lambda_{\text{KD}}=0.6$ (\texttt{blake2b} caching sped epochs $7.65\times$; Fig.~\ref{fig:kd}). Unlike brittle spikes from hard supervision (\texttt{M0}), block-max KD (\texttt{M3}) forms 80~ms plateaus reinforced by causal moving average $\bar{p}_{t,h}=\frac{1}{K}\sum_{j=0}^{K-1} p_{t-j,h}$ ($K\in\{5,7,10\}$, $<50$ cycles/fr) or Schmitt hysteresis ($0.5\times$ reset, 1.0~s cooldown).

\subsection{Architecture Layer: Ring Buffer, INT8 SIMD, and SRAM Residency}\label{sec:method_ring}

\subsubsection{Three-Tier Non-Cacheable Traffic Model}
Extending Fast WaveNet FIFO analysis~\cite{paine2016fastwavenet} to width $e\in\{1,2,4\}$~B across $C$ channels, kernel $K$, $B=1+SR$ blocks, and $L_{\text{tot}}=\sum_{i=0}^{B-1}(K-1)d_i$, channel-major \texttt{cache[C][L\_tot]} (\texttt{FW-Base}) in non-cacheable PSRAM (\texttt{MAIR=0x44}) incurs $eCB(K-1)$ tap reads, $2eC(L_{\text{tot}}-B)$ \texttt{memmove} bytes, and $eCB$ writes ($V_{\text{shift}}$), plus $eCL_{\text{tot}}$ \texttt{isfinite()} reads ($V_{\text{naive}}$). A zero-copy ring touches only $K-1$ past taps and one slot per block:
\begin{equation}\label{eq:psram_bytes}
\begin{aligned}
  V_{\text{shift}}(e) &= e C\bigl(2 L_{\text{tot}} + B(K-2)\bigr), \quad V_{\text{ring}}(e) = e C B K, \\
  V_{\text{naive}}(e) &= e C\bigl(3 L_{\text{tot}} + B(K-2)\bigr).
\end{aligned}
\end{equation}
Both ratios $\rho_{\text{ring}}\triangleq V_{\text{shift}}/V_{\text{ring}}=\mathbf{10.00\times}$ and $\rho_{\text{cache}}\triangleq V_{\text{naive}}/V_{\text{ring}}=\mathbf{14.70\times}$ are width-invariant ($e=4$: 102,400/150,528$\to$10,240~B; $e=1$: 37,632$\to$2,560~B), breaking $\Theta(eCS\cdot 2^R)$ scaling to $\Theta(eCBK)$.

\subsubsection{Bitmasked Ring, Amdahl Model, and IEEE-754 Parity}
Because each block history $L_i=4d_i\in\{4,8,16,32,64\}$ is a power of two, time-major \texttt{cache[376][32]} (\texttt{FW-Ring}) indexes taps $k\in\{0,1,2,3\}$ from counter $n$ via single-cycle bitwise AND:
\begin{equation}\label{eq:bitmask}
\begin{aligned}
  \mathrm{slot}_{i,k}(n) &= \bigl((n \mathbin{\&} (L_i - 1)) + k\,d_i\bigr) \mathbin{\&} (L_i - 1), \\
  \mathbf{h}_{i,\mathrm{slot}_{i,0}(n)} &\leftarrow \mathbf{x}_i^{(n)} \qquad (\text{contiguous burst}).
\end{aligned}
\end{equation}
At $e=4$, this replaces 2,048 scattered 4~B loads and 512 \texttt{memmove}s with 64 contiguous 128~B reads and 16 writes at fixed 48,964~B ABI (Fig.~\ref{fig:ring}(a)--(b)); placing 832~B activations and 5,536~B MFCC scratch in SRAM lifts full-pipeline reduction to \textbf{34.03$\times$} (430,566$\to$12,652~B/fr). Two-frame packet latency follows an Amdahl model:
\begin{equation}\label{eq:amdahl}
\begin{aligned}
  \bar{T}_{\text{pkt}} = 2\Bigl(&T_{\text{MFCC}} + T_{\text{MAC+wt}}(f_{\text{CPU}}, \mathrm{CPI}) \\
  &+ \frac{V_{\text{state}}(e,\mathcal{L})}{\mathrm{BW}_{\text{eff}}(\mathrm{WS}_{\text{QSPI}})} + N_{\text{scat}}\,t_{\text{OH}}(\mathrm{WS}_{\text{QSPI}})\Bigr) + T_{\text{sys}},
\end{aligned}
\end{equation}
where $T_{\text{sys}}$ captures RTOS, wireless, and audio preemption. Enforcing tap order, \texttt{\#error} against \texttt{\_\_FAST\_MATH\_\_}, and \texttt{-fno-fast-math -ffp-contract=off}~\cite{ieee754_2019,monniaux2008floatingpoint} preserves 0.0 bit-exact M33 parity and protects \texttt{isfinite()} guards.

\subsubsection{ARMv8-M \texttt{\_\_SMLAD} INT8 SIMD and On-Chip SRAM Residency}
\begin{figure*}[!t]
  \centering
  \includegraphics[width=0.61\textwidth]{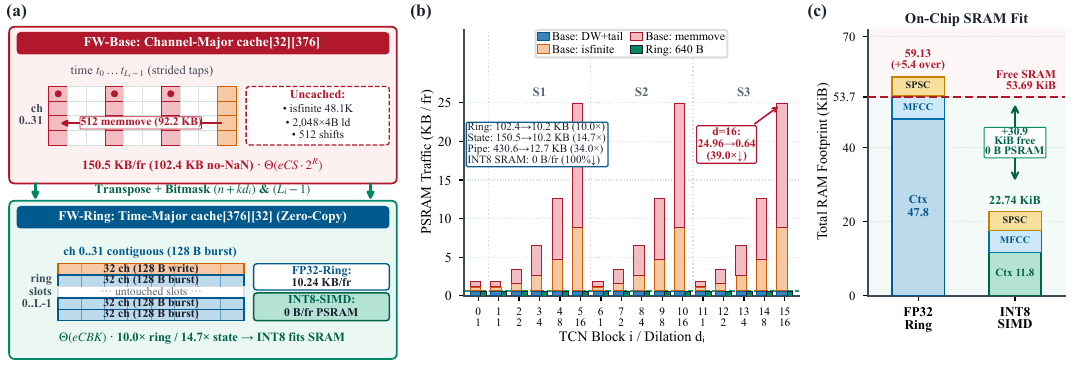}
  \caption{PSRAM layout, byte cuts, and SRAM fit on \texttt{ARCH127}. (a) \texttt{FW-Base} vs.\ bitmasked \texttt{FW-Ring} (10.24~KB/fr) and \texttt{INT8-SIMD} (0~B/fr state PSRAM). (b) Per-block cuts ($10.00\times$ ring, $14.70\times$ state, $34.03\times$ pipeline). (c) \texttt{FP32-Ring} (59.13~KiB) overflows 53.69~KiB SRAM; \texttt{INT8-SIMD} (22.74~KiB) fits on-chip ($+30.95$~KiB margin; Flash weights).}
  \label{fig:ring}
\end{figure*}

We quantize BatchNorm-folded \texttt{ARCH127} (error $7.15\times 10^{-7}$) with symmetric per-channel \texttt{int8} weights ($q_w\in[-127,127]$) and per-tensor \texttt{int8} activations via LSQ-QAT (0.0 \texttt{int8}$\times$\texttt{int8}$\to$\texttt{int32} error). On Cortex-M33, \texttt{SXTB16} packs channel pairs into single-cycle \texttt{\_\_SMLAD} dual-MACs with \texttt{SMMULR}/\texttt{SSAT} rescaling (0 FP ops). Quantization unlocks SRAM residency: \texttt{FP32-Ring} ($48{,}964+832+5{,}536+5{,}212=60{,}544$~B $=59.13$~KiB) exceeds $53.69$~KiB SRAM and spills state to PSRAM (10,240~B/fr), whereas \texttt{int8} shrinks the ring $4.00\times$ to 12,032~B (12,040~B context) and total RAM to $12{,}040+496+5{,}536+5{,}212=23{,}284$~B ($22.74\le 53.69$~KiB, $+30.95$~KiB margin; 53,424~B weights in XIP Flash), eliminating KWS state-cache PSRAM traffic ($V_{\text{state}}=0$~B/fr; Fig.~\ref{fig:ring}(c)).

\subsection{Acoustic Front-End Layer: Coherence Bound, Dual-Path Routing, and Reset}\label{sec:method_frontend}

\subsubsection{Asymptotic Coherence-Limited Linear ERLE Bound}
From synchronized S3 reference $r(n)$ and echo $m(n)$, Welch estimation (\texttt{nperseg=1024}, Hann) yields $H_1(f)=S_{rm}(f)/S_{rr}(f)$ and coherence $\gamma^2(f)=|S_{rm}(f)|^2/(S_{rr}(f)S_{mm}(f))$, bounding asymptotic linear ERLE:
\begin{equation}\label{eq:fir_bound}
  \widehat{\ERLE}_{\text{LTI}} = 10\log_{10}\!\left(\frac{\int S_{mm}(f)\,df}{\int \bigl(1 - \gamma^2(f)\bigr)\, S_{mm}(f)\,df}\right).
\end{equation}
On \texttt{Shell-Echo}, gain swung $48.5\times$ from $|H_1|=0.084$ (100--300~Hz) to mean $4.070$ in 600--1000~Hz (peak 8.93 at 890.6~Hz), and power-weighted $\bar{\gamma}^2_{\text{eff}}=0.772$ capped linear ERLE at $\widehat{\ERLE}_{\text{LTI}}=\mathbf{6.42}$~dB (unweighted 600--1000~Hz $\bar{\gamma}^2=0.581\Rightarrow 3.78$~dB), motivating nonlinear WebRTC AECM4 (\texttt{echoMode=4}, \texttt{cngMode=false})~\cite{webrtc_apm,ivry2021aec}.

\subsubsection{Dual-Path Routing and Stage~B Barge-In Invariants}
Because serial NS attenuates quiet wake words ($-7.19$~dB broadband / $-7.79$~dB in 3--7~kHz) while unbounded AGC2 clips Path-B residuals at 32,768~\cite{iwamoto2022artifacts,gao2020gaininvariant,sato2022switch,silerovad2024}, we decouple KWS and APM via holdover counters reset whenever $R_n\ge 64$ ($h_{\text{KWS}}(n)\in[0,22]$ in 20~ms packets for 440~ms PA ringdown; $h_{\text{AGC}}(m)\in[0,35]$ in 10~ms subframes for 350~ms holdover) with $\mathcal{F}_4(\cdot)\triangleq\mathcal{F}_{\text{AECM4}}(\mathbf{x}_{\text{HPF}}[m],\mathbf{r}[m])$:
\begin{equation}\label{eq:dual_path}
\begin{aligned}
  \mathbf{u}_{\text{KWS}}[n] &= \begin{cases}
    \mathbf{x}_{\text{raw}}[n], & \text{idle} \land h_{\text{KWS}}(n)=0, \\
    \varnothing\;\text{(gate+reset)}, & \text{otherwise},
  \end{cases} \\
  \mathbf{y}_{\text{APM}}[m] &= \begin{cases}
    \mathcal{F}_4(\cdot), & h_{\text{AGC}}(m) > 0, \\
    \mathcal{G}_{\text{AGC2}}^{\text{bnd}}\bigl(\mathcal{F}_4(\cdot)\bigr), & h_{\text{AGC}}(m)=0.
  \end{cases}
\end{aligned}
\end{equation}
Path~A routes raw-mic audio to KWS (ring reset on reopen, head-6 threshold \texttt{0.80f}); Path~B pairs AECM4 with bounded AGC2 (\texttt{init=4~dB}, \texttt{max=15~dB}, \texttt{headroom=6~dB}, \texttt{max\_noise=-52~dBFS}), bypassed during $h_{\text{AGC}}(m)>0$. Three Stage~B invariants (\texttt{FW-Cavity}) harden multi-turn dialogue: (i) a 5,212~B SRAM lock-free SPSC ring removing PSRAM spinlock jitter while bypassing APM in S1; (ii) an adaptive echo-floor guard tracking non-speech residual $\hat{e}_{\text{floor}}[n]$ ($\tau_\uparrow\in\{4,32,64\}$, $\tau_\downarrow=16$) admitting barge-in after 200~ms blanking ($n_{\text{play}}>10$) and six frames above $\tau_{\text{gate}}[n]$ (1-frame grace, 12-frame hold):
\begin{equation}\label{eq:barge_guard}
\begin{aligned}
  \tau_{\text{gate}}[n] &= \max\!\bigl(3\,\hat{e}_{\text{floor}}[n],\, 24\bigr), \\
  \mathrm{admit}[n] &= \VAD[n] \land \Bigl(\sum_{j=0}^{5}\mathbb{I}_{n-j} = 6\Bigr),
\end{aligned}
\end{equation}
where $\mathbb{I}_q \triangleq \mathbb{I}[n_{\text{play}}>10 \land \neg\mathrm{echo}[q] \land E_{\text{out}}[q]\ge\tau_{\text{gate}}[q]]$; and (iii) a \emph{dual-state reset invariant} resetting both the echo chain (\texttt{WebRtcAecm}, HPF, NS, \texttt{ref\_hold\_frames}) and stateful \texttt{GainController2} (\texttt{AGC2}) in \texttt{rc6\_apm\_reset\_echo()} per turn, stopping prior S2 speech gain from leaking into low-ref pauses ($h_{\text{AGC}}=0$).

%% file: sections/sec5_setup.tex
\section{Experimental Setup and Two-Stage Protocol}\label{sec:setup}

Evaluation spans four stages detailed in Supplementary Table~S-I (crosswalks in Table~S-II; SHA-256 ledger in Table~S-X): public benchmarks (Track~1A/1B), a 7-keyword corpus (Track~2), Stage~A live BK7258 silicon, and Stage~B Cortex-M33 QEMU with \texttt{repro\_kit/}. Structured ablations report accuracy, Flash/SRAM footprint, 100~Hz MMAC/s, QEMU instruction counts, $\mathrm{CPI}=1.2$ timing estimates, live $\RTF$, datasheet dynamic energy proxy, and Stage~B ERLE.

\emph{Datasets, Causal Baselines, and Quantization:} Track~1A evaluates official Google Speech Commands~v2~\cite{warden2018speechcommands} (105,829 1~s clips; 11,005 test, 250 speakers; 4,888 GSC-12; 2.475~h negative stream, 4,074 positives, 239 speakers) over three seeds, comparing \texttt{ARCH127} against non-causal (\texttt{TC-ResNet8}~\cite{choi2019tcresnet}, \texttt{DS-CNN}, \texttt{BC-ResNet}) and strictly causal 100~Hz state-cached \texttt{DS-CNN-Causal-40K} and \texttt{BC-ResNet-Causal-40K} (Kaldi log-Mel, 0.0 leakage, $\le 9.54\times 10^{-7}$ chunk error), 3-seed symmetric per-channel \texttt{int8} PTQ/LSQ-QAT (0.0 integer error), a 16-decoder causal smoothing sweep under 10-head (0.10~FA/h/kw) and per-keyword (1.0~FA/h/kw) budgets, and five SNRs (Clean--0~dB). Track~1B benchmarks compiled-C FAs across 354 human speakers (1,984 SpeechOcean762 EN, 248 speakers~\cite{zhang2021speechocean762}; 880 AISHELL-3 ZH, 106 speakers~\cite{shi2021aishell3}; 3.185~h) and 606 unseen Kokoro-82M clips (31 voices~\cite{hexgrad2025kokoro}). Track~2 trains 7-head \texttt{Distill-136} (41,475 ex./epoch, 12 epochs, \texttt{AdamW}) with speaker-disjoint holdouts, sealed 1,749-clip \texttt{TEST}, and read-only probes.

\emph{Stage~A Silicon, Stage~B QEMU, Statistics, and Open Kit:} Stage~A evaluates three 480~MHz BK7258 boards stratified by AP load (20~ms packets, 50~pkt/s, two 100~Hz KWS frames/pkt): heavy WebRTC+Silero AP on Unit~G1 ($\varnothing$140~mm) and light Speex+RNN-VAD AP on Units~A/B2 ($\varnothing$100~mm), logging $\RTF$, overflows, wakes, and SAR-ADC rails ($n=205$). Ablations \texttt{C0}--\texttt{C5} link WebRTC APM~2.1~\cite{webrtc_apm} and Silero VAD~v6.2.3~\cite{silerovad2024} across \texttt{R0}/\texttt{R1}/\texttt{R2}. Stage~B cross-compiles (\texttt{arm-none-eabi-gcc 10.3.1}, \texttt{-O3 -fno-fast-math -ffp-contract=off}) four MDTC kernels on \texttt{qemu-system-arm} (\texttt{mps2-an505 -cpu cortex-m33}) over 3,628 100~Hz frames ($\mathrm{CPI}=1.2$ timing + datasheet proxy), 7 cavity scenarios, and 4 pre-OTA gates. Contrasts pair 10,000-resample speaker-clustered bootstrap 95\% CIs and speaker Wilcoxon tests with clip-level exact McNemar tests; zero-event bounds use upward-rounded Rule-of-Three ($3/T_h$). \texttt{repro\_kit/verify\_all.py} runs 5/5 checks (12/12 SHA-256). All bench/phone captures were recorded by the author without child or third-party subjects.

%% file: sections/sec6_results.tex
\section{Evaluation Results and Cross-Layer Ablations}\label{sec:results}

Sections~\ref{sec:res_gsc}--\ref{sec:res_frontend} evaluate GSC~v2 causal SOTA and QAT, 354-speaker human FA, M33 \texttt{\_\_SMLAD} SIMD and AP-stratified live telemetry, and Stage~B OOS/waterfall attribution (Tables~S-I--S-II map tracks and IDs).

\subsection{Public Benchmark (GSC~v2): Causal SOTA, INT8 QAT, and Smoothing}\label{sec:res_gsc}

\begin{table*}[!t]
  \centering
  \caption{GSC~v2 100~Hz Causal SOTA, Real INT8 QAT, Causal Decoding, and 5-SNR Results (3 Seeds, Mean $\pm$ Std)}
  \label{tab:gsc_ablation}
  \scriptsize
  \setlength{\tabcolsep}{1.75pt}
  \renewcommand{\arraystretch}{0.82}
  \begin{tabularx}{\textwidth}{@{}>{\raggedright\arraybackslash}Xccccccc@{}}
    \toprule
    \multicolumn{8}{@{}l}{\textbf{Part A: Strict 100~Hz Causal-to-Causal SOTA vs.\ Non-Causal Reference on Official GSC~v2 (4,888 GSC-12; 11,005 Full Test; 250 Speakers)}} \\
    \textbf{Architecture (Mode / Rate)} & \textbf{Folded} & \textbf{Stream MMAC/s} & \textbf{INT8 Cache} & \textbf{RF (ms)} & \textbf{GSC-12 Acc (\%)} & \textbf{Full 11K Acc (\%)} & \textbf{0~dB (\%)} \\
    \midrule
    \textbf{\texttt{ARCH127-INT8-QAT} (Ours, 100~Hz Causal)} & \textbf{40,012}$^\dagger$ & \textbf{3.83} ($1.00\times$) & \textbf{11.75~KiB} & 3,785 & \textbf{94.72 $\pm$ 0.09} & \textbf{94.27 $\pm$ 0.69} & \textbf{70.94} \\
    \texttt{ARCH127-FP32} (Ours, 100~Hz Causal) & 40,012 & 3.83 ($1.00\times$) & 11.75~KiB & 3,785 & 93.96 $\pm$ 0.53 & 94.17 $\pm$ 0.50 & 70.41 \\
    \texttt{DS-CNN-Causal-40K}~\cite{zhang2017helloedge} (100~Hz Causal) & 38,158 & 80.43 ($21.02\times$) & 79.45~KiB & 675 & 93.68 $\pm$ 0.52 & 92.53 $\pm$ 0.43 & 73.27 \\
    \texttt{BC-ResNet-Causal-40K}~\cite{kim2021bcresnet} (100~Hz Causal) & 32,000 & 20.80 ($5.43\times$) & 7.22~KiB & 1,105 & 95.12 $\pm$ 0.13 & 93.41 $\pm$ 0.35 & 70.14 \\
    \texttt{DS-CNN-40K}~\cite{zhang2017helloedge} (Non-Causal, 10 / 1~Hz) & 38,158 & 279.67 / 28.54 & -- & 1,000 & 94.97 $\pm$ 0.12 & 93.18 $\pm$ 0.17 & -- \\
    \texttt{BC-ResNet-40K}~\cite{kim2021bcresnet} (Non-Causal, 10 / 1~Hz) & 32,000 & 130.23 / 13.29 & -- & 1,000 & 95.04 $\pm$ 0.19 & 93.44 $\pm$ 0.28 & -- \\
    \bottomrule
  \end{tabularx}\\[1pt]
  \begin{tabularx}{\textwidth}{@{}>{\raggedright\arraybackslash}Xccccccc@{}}
    \toprule
    \multicolumn{8}{@{}l}{\textbf{Part B: Streaming Completion KD, Real INT8 QAT, and Strictly Causal Temporal Decoding (2.475~h Stream, 4,074 Pos., 239 Speakers)}} \\
    \textbf{System / Ablation Arm (Suite)} & \textbf{Decoder} & \textbf{Top-1 (\%)} & \textbf{Agg.\ FRR@0.5 (\%)} & \textbf{Agg.\ FRR@1.0 (\%)} & \textbf{Per-KW @0.5 / 1.0 (\%)} & \textbf{20 / 0~dB (\%)} & \textbf{$\Delta$Lat} \\
    \midrule
    \texttt{M0} $\to$ \texttt{M3} BlkMax-KD (P2-3, 5-arm)$^\ast$ & Raw ($K=1$) & 87.72 $\to$ 89.77 & 58.14 $\to$ 45.57 & 54.77 $\to$ 41.82 & -- & -- & +0.0~ms \\
    \texttt{GSC-Teacher} (583.3K, 12.5~Hz, U3) & Raw / \texttt{MA(2)} & 94.84 $\pm$ 0.34 & 40.00 / 59.07 & 35.20 / 55.69 & 14.63 / 12.15 (\texttt{MA2}: 20.88) & -- & +36.8~ms \\
    \texttt{M0-FP32} (Hard-Only, 100~Hz, U3) & Raw / \texttt{MA(7)}$^\ddagger$ & 89.27 $\pm$ 0.16 & 53.48 / 60.67 & 46.99 / 52.18 & 32.09 / 24.78 & 89.76 / 66.70 & +30.8~ms \\
    \texttt{M3-FP32} (BlkMax-KD, 100~Hz, U3) & Raw / \texttt{MA(7)}$^\ddagger$ & 91.12 $\pm$ 0.19 & 49.25 / \textbf{42.85} & 42.27 / 42.55 & 22.54 / 18.45 & 91.43 / \textbf{69.83} & +29.7~ms \\
    \textbf{\texttt{M3-INT8-QAT} (39.01~KiB, 100~Hz, U3)} & \textbf{Raw / \texttt{MA(7)}$^\ddagger$} & \textbf{91.19 $\pm$ 0.17} & 45.40 / 43.45 & 41.10 / \textbf{40.03} & \textbf{21.16 / 17.44} ($\pm 1.37$) & \textbf{91.55} / 69.82 & \textbf{+29.8~ms} \\
    \bottomrule
  \end{tabularx}\\[1pt]
  \parbox{\textwidth}{\scriptsize $^\dagger$7-head firmware: 39,847 (3.8112~MMAC/s); GSC-12: 40,012~B (39.07~KiB); 10-head \texttt{M3}: 39,946~B. Static PTQ matches FP32 (93.97\%/94.20\%); non-causal \texttt{TC-ResNet8-40K}~\cite{choi2019tcresnet}: 91.62\%/91.49\%. $^\ast$\texttt{Exp-P2-3} seeds $\{42, 123, 2026\}$ (\texttt{M0} 54.77\%, \texttt{M1} 44.41\%, \texttt{M2} 47.70\%, \texttt{M2b} 45.66\%, \texttt{M3} 41.82$\pm$1.47\%); \texttt{Exp-U3} seeds $\{42, 123, 2025\}$, exact \texttt{int8}$\times$\texttt{int8}$\to$\texttt{int32} (0.00 error). $^\ddagger$All three U3 100~Hz rows consistently report \texttt{Raw / MA(7)} (selected via a 16-decoder structural causal sweep on the 2.475~h evaluation stream, Table~S-VI); \texttt{MA(10)} gives Agg.\ @0.5/1.0: \texttt{M0} 68.42/57.48\% ($+45.5$~ms), \texttt{M3-FP32} 44.72/39.46\% ($+44.2$~ms, $+18.02$~pp vs.\ \texttt{M0}), \texttt{M3-QAT} 44.55/41.56\% ($+44.3$~ms). Agg.\ $=0.10$, Per-KW $=1.0$~FA/h/kw (\texttt{yes} 5.73\%, \texttt{stop} 8.60\%, \texttt{up} 9.88\%; Tables~S-VI--S-VII).}
\end{table*}

\begin{figure*}[!t]
  \centering
  \includegraphics[width=0.53\textwidth]{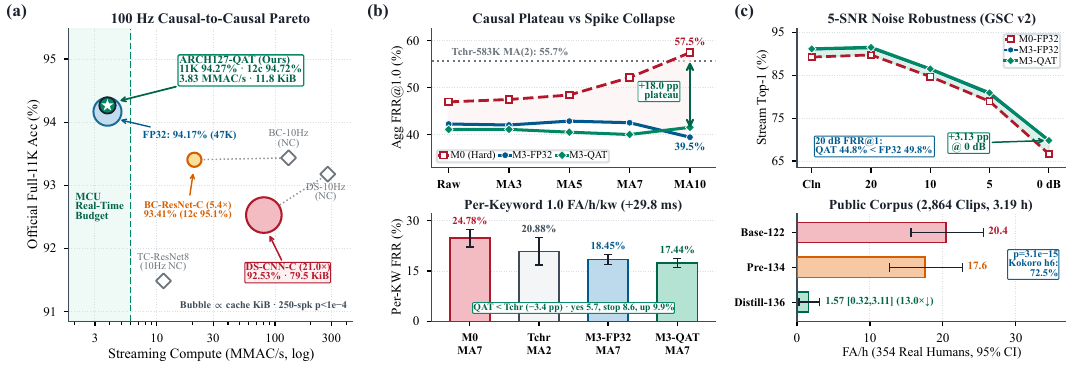}
  \caption{GSC~v2 causal Pareto, decoding, 5-SNR, and 354-speaker human CIs. (a) 100~Hz Pareto (MMAC/s vs.\ 11K Acc, bubble $\propto$ cache KiB). (b) \texttt{MA(10)} degrades \texttt{M0} (57.48\%) while improving \texttt{M3-FP32} (39.46\%, $+18.02$~pp); per-kw \texttt{MA(7)} puts \texttt{M3-QAT} (17.44\%) ahead of smoothed teacher (20.88\%). (c) 5-SNR Top-1 and 354-speaker human FA (1.57 vs.\ 20.41~FA/h).}
  \label{fig:public}
\end{figure*}

\emph{100~Hz Causal SOTA and Real INT8 QAT:} Table~\ref{tab:gsc_ablation} Part~A and Fig.~\ref{fig:public}(a) separate Official~11K (250 speakers) from balanced GSC-12 (247 speakers) on GSC~v2~\cite{warden2018speechcommands}. On Official~11K, \texttt{ARCH127-FP32} beat \texttt{DS-CNN-Causal-40K} by $+1.64$~pp (speaker-clustered CI $[+0.95, +2.34\%]$, $p<0.0001$) at $21.02\times$ fewer MAC/s and $6.76\times$ smaller cache, and beat \texttt{BC-ResNet-Causal-40K} by $+0.76$~pp ($[+0.37, +1.14\%]$, $p<0.0001$) at $5.43\times$ fewer MAC/s. Three-seed LSQ-QAT (0.00 integer error) lifted GSC-12 $+0.76$~pp over FP32 ($[+0.22, +1.61\%]$, $p<0.0001$, $5.9\times$ tighter std) and matched FP32 on 11K (94.27\%, $p=0.21$; PTQ $p\ge 0.64$), trading 0.40~pp on GSC-12 vs.\ \texttt{BC-ResNet-Causal-40K} and 2.33~pp at 0~dB vs.\ \texttt{DS-CNN-Causal-40K} while beating \texttt{BC-ResNet-Causal-40K} at 0~dB; even 1~Hz non-causal windows stayed $3.47\text{--}7.46\times$ costlier.

\emph{Streaming KD, Causal Smoothing, and 5-SNR Robustness:} Clip-trained causal models hit 51.76--59.65\% cold FRR@1.0~FA/h, necessitating~\eqref{eq:masks}--\eqref{eq:kd_total}. In 5-arm raw ablation (\texttt{Exp-P2-3}; Table~\ref{tab:gsc_ablation} Part~B), \texttt{M3} cut aggregate FRR@1.0 by 12.95~pp vs.\ \texttt{M0}, tightened seed std 5.9--8.4$\times$ ($\pm 1.04\%$ vs.\ \texttt{M2} $\pm 8.74\%$), and cut raw FA/h $1.27\times$ below the 583.3K teacher (14.81 vs.\ 18.86; valleys $W=8, T=2.0, \lambda_{\text{KD}}=0.6$, Table~S-VII). From a 16-decoder structural sweep on the 2.475~h evaluation stream (\texttt{Exp-U3}; Fig.~\ref{fig:public}(b), Table~S-VI, unadjusted across decoders/SNRs), \texttt{MA(7)} ($+29.8$~ms) was applied uniformly across all 100~Hz rows. Under per-kw 1.0~FA/h/kw, \texttt{M3-INT8-QAT} hit \textbf{17.44$\pm$1.37\%} ($-7.31$~pp vs.\ \texttt{M0}, $G=239$ CI $[+6.47, +8.13\%]$, $p<0.0001$; $-1.01$~pp vs.\ \texttt{M3-FP32}, $p<0.0001$), beating the smoothed teacher (20.88\%). At stricter 10-head 0.10~FA/h/kw, \texttt{MA(7)} improved \texttt{M3-INT8-QAT} (40.03\%) while hurting \texttt{M0} (52.18\%; \texttt{MA(10)} widened \texttt{M3-FP32} vs.\ \texttt{M0} to $+18.02$~pp, $p<0.0001$). Across Clean--0~dB (Fig.~\ref{fig:public}(c), Table~S-VI), \texttt{M3} led \texttt{M0} $+1.7\text{--}3.1$~pp Top-1, \texttt{M3-QAT} beat \texttt{M3-FP32} at 20~dB (44.80\% vs.\ 49.83\%), and 12-class QAT beat FP32 at all SNRs.

\subsection{Multi-Keyword Distillation and 354-Speaker Real-Human Evaluation}\label{sec:res_distill}

Table~\ref{tab:distill} separates Track~2 DEV selection (Part~A) from independent real-human and unseen-TTS tests (Part~B). Selecting on the 2.767~h DEV stream locked \texttt{Distill-136} at epoch~8, cutting DEV FAs $4.01\times$ vs.\ \texttt{OWW-Teacher} (CI $[3.24, 5.00]$) with 0/1,524 omissions and 302/323 five-phase hits; on DEV-1757 it lifted recall $+5.21$~pp over \texttt{PreDistill-134} ($p=0.0222$) and cut negative FAR $2.12\times$/$2.55\times$ ($p\le 0.0108$).

\begin{table*}[!t]
  \centering
  \caption{Track~2 DEV Selection and Independent 354-Speaker Real-Human / Unseen-TTS Evaluation (95\% CIs)}
  \label{tab:distill}
  \scriptsize
  \setlength{\tabcolsep}{1.75pt}
  \renewcommand{\arraystretch}{0.82}
  \begin{tabularx}{\textwidth}{@{}>{\raggedright\arraybackslash}Xrrrrcc>{\raggedright\arraybackslash}p{4.45cm}@{}}
    \toprule
    \multicolumn{8}{@{}l}{\textbf{Part A: Track~2 7-Head DEV Selection Benchmark, DEV-1757 Parity, and Read-Only Engineering Probes at Fixed Threshold 0.50}} \\
    \textbf{Model (Rate)} & \textbf{Folded} & \textbf{H0--5} & \textbf{H6} & \textbf{Omit} & \textbf{2.77~h DEV FA} & \textbf{323$\times$5 Joint} & \textbf{DEV-1757 (600~ms) \& Probes [Wilson 95\% CI]} \\
    \midrule
    \texttt{Base-122} (\texttt{ARCH121}, 100~Hz) & 32,935 & -- & -- & --$^\dagger$ & -- & -- & DEV 96.53\% / 8.37\% (123); PCM $2.42\times 10^{-4}$ (FAIL) \\
    \texttt{Ref-127} (100~Hz, pre-KD cap) & 39,847 & 212 & -- & -- & 120 [43.37] & -- & Pure-DEV selection cap ($\le 120$ events)$^\ddagger$ \\
    \texttt{OWW-Teacher} (12.5~Hz GRU) & 56,519$^\ddagger$ & 216 & 179 & 0 & 429 [155.04] & 293 [87.1, 93.4\%] & Phone 20/20; \texttt{Field-U1} 2/5 $[11.8, 76.9]$, 0/5 $[0.0, 43.4]$ \\
    \textbf{\texttt{Distill-136} (100~Hz, ours)} & \textbf{39,847} & \textbf{218} & 166 & \textbf{0}$^\S$ & \textbf{107 [38.67]} & \textbf{302 [90.3, 95.7\%]} & DEV \textbf{97.22\% / 3.95\%} (58); Phone \textbf{20/20}; \texttt{U1} \textbf{5/5, 5/5} \\
    \bottomrule
  \end{tabularx}\\[1pt]
  \begin{tabularx}{\textwidth}{@{}>{\raggedright\arraybackslash}Xcccc>{\raggedright\arraybackslash}p{4.10cm}@{}}
    \toprule
    \multicolumn{6}{@{}l}{\textbf{Part B: Strictly Independent Held-Out Real-Human (354 Speakers) and Unseen-TTS C-Engine Evaluation (10,000-Resample Speaker-Clustered 95\% CIs)}} \\
    \textbf{Independent Corpus (Scale / Speakers)} & \textbf{Op.\ Pt.} & \textbf{\texttt{Base-122} (\texttt{ARCH121})} & \textbf{\texttt{PreDistill-134}} & \textbf{\texttt{Distill-136} (Ours)} & \textbf{Spk.\ Wilcoxon $p$ / Clip Exact McNemar $p$ (vs.\ 122 / 134)} \\
    \midrule
    SpeechOcean762 (1,984 EN, 248 spk, 2.23~h) & 0.50/0.80 & 22.45 [16.44, 28.89] & 17.51 [11.76, 24.02] & \textbf{1.80 [0.44, 3.67]} & $8.87\times 10^{-9}$ / $8.41\times 10^{-7}$; McN.\ $7.46\times 10^{-11}$ / $1.49\times 10^{-9}$ \\
    SpeechOcean762 (1,984 EN, 248 spk, 2.23~h) & 0.80 & 10.78 [6.67, 15.35] & 5.39 [2.67, 8.62] & \textbf{0.00 [$<$1.35]$^\P$} & $2.70\times 10^{-5}$ / $0.0022$; CC-BY 127 spk: \textbf{0.00} ($<$5.45$^\P$) \\
    AISHELL-3 (880 ZH, 106 spk, 0.96~h) & 0.50 & 11.47 [5.15, 18.99] & 19.82 [10.70, 29.91] & \textbf{1.04 [0.00, 3.26]} & $0.0329$ / $0.0036$; McN.\ $0.0005$ / $2.98\times 10^{-6}$ (1 EN h6) \\
    \textbf{Combined Human (2,864, 354 spk, 3.19~h)} & \textbf{0.50/0.80} & 20.41 [15.62, 25.55] & 17.58 [12.71, 22.69] & \textbf{1.57 [0.32, 3.11]} & $\mathbf{2.81\times 10^{-10}}$ / $2.04\times 10^{-8}$; McN.\ $\mathbf{3.11\times 10^{-15}}$ / $1.64\times 10^{-15}$ \\
    Unseen Kokoro Pos (303 / 69 h6; 31 / 23 v.) & 0.50 & 52.48 / 2.90\% & 44.88 / 10.14\% & \textbf{58.09 / 72.46\%} & h6 CI $[57.97, 85.51]$; Wilc.\ $\mathbf{4.27\times 10^{-5}}$, McN.\ $\mathbf{7.11\times 10^{-15}}$ \\
    Unseen Kokoro Conf.\ Neg (303, 31 v.) & 0.50/0.80 & 400.51 [313.00, 489.26] & 311.51 [181.23, 432.76] & 298.79 [205.53, 398.33] & n.s.\ ($p=0.09\text{--}0.91$, high cluster $\text{ICC}=0.245$, $D_{\text{eff}}=3.15$) \\
    \bottomrule
  \end{tabularx}\\[1pt]
  \parbox{\textwidth}{\scriptsize $^\dagger$\texttt{Base-122} identical peaks on 14/14 prefixes. $^\ddagger$\texttt{PreDistill-134} (39,847): DEV 92.01\%/10.07\% (148 negs); \texttt{OWW-Teacher}: 56,519 GRU on frozen ONNX. $^\S$0/1,524 $[0.0, 0.3\%]$; PCM16 max err $3.30\times 10^{-5}$ / $4.37\times 10^{-5}$ (0 flips); Phone 20/20 $[83.9, 100.0\%]$; \texttt{U1} 5/5 $[56.6, 100.0\%]$. $^\P$Rule-of-Three 95\% upper bound ($3/T_h$, rounded up): SO762 0.80 (2.227~h) $<1.35$; CC-BY 514 (0.551~h, $p\le 0.0022$) $<5.45$~FA/h. Exact McNemar is clip-level; bootstrap and Wilcoxon are speaker-clustered ($\text{ICC}\le 0.049$, $D_{\text{eff}}\le 1.34$).}
\end{table*}

Across 354 human speakers (SpeechOcean762~\cite{zhang2021speechocean762} + AISHELL-3~\cite{shi2021aishell3}; Table~\ref{tab:distill} Part~B), low $\text{ICC}\le 0.049$ confirmed minimal clustering bias. \texttt{Distill-136} cut SpeechOcean762 FAs to 2.25~FA/h at 0.50 ($10.4\times$/$8.6\times\downarrow$, $p\le 9.36\times 10^{-7}$), 1.80 at 0.50/0.80 (zero h6 alarms), and 0.00 at 0.80 ($<1.35$~FA/h; CC~BY~4.0 514-clip split $<5.45$~FA/h). On AISHELL-3 (0.959~h), the lone trigger hit English head~6 (\emph{``Hi Bontoys''}), leaving 0 alarms across all four Mandarin heads ($<3.13$~FA/h) and \textbf{1.57~FA/h} combined. On unseen Kokoro TTS~\cite{hexgrad2025kokoro}, head-6 recall jumped $25.0\times$ to 72.46\% (62.32\% at 0.80), while sparse head~2 (\emph{``Hey Tuya''}, 147 vs.\ 1,053 clips) stayed 3/69 ($[1.5, 12.0\%]$) and voice clustering ($\text{ICC}=0.245$) made confusable negatives non-significant ($p=0.09\text{--}0.91$).

\subsection{Cortex-M33 INT8 SIMD, SRAM Residency, and Three-Board Live Silicon}\label{sec:res_mcu_live}

\begin{table*}[!t]
  \centering
  \caption{Cortex-M33 QEMU Four-Kernel SIMD Profile, SRAM Residency, and Stratified Three-Board Live Telemetry (3.032~h)}
  \label{tab:mcu_live}
  \scriptsize
  \setlength{\tabcolsep}{1.70pt}
  \renewcommand{\arraystretch}{0.81}
  \begin{tabularx}{\textwidth}{@{}>{\raggedright\arraybackslash}Xccccccc@{}}
    \toprule
    \multicolumn{8}{@{}l}{\textbf{Part A: Compiled ARM Cortex-M33 QEMU 4-Kernel Profile (3,628 100~Hz Frames), Flash/SRAM Residency, Parity, and Dynamic Proxy}} \\
    \textbf{Kernel / Flags (Cortex-M33 QEMU)} & \textbf{State PSRAM (B/fr)} & \textbf{Flash / RAM (KiB)} & \textbf{M33 Insns/fr} & \textbf{Est.\ c/M$^\ast$} & \textbf{Est.\ ms$^\ast$} & \textbf{Parity / Gate} & \textbf{Dyn.\ Proxy$^\dagger$} \\
    \midrule
    \texttt{FW-Base} (\texttt{-O2} strict, FP32 shift) & 150,528 (430,566) & 155.65 / 59.13 (PSRAM) & 411.2K ($1.00\times$) & 12.95 & 2.06 & 0.00\% / $-2$ PASS & 439.27~$\mu$J ($1.00\times$) \\
    \texttt{FW-Ring} (\texttt{-O3} strict, \texttt{fp32\_ring}) & 10,240 (12,652) & 155.65 / 59.13 (PSRAM) & 257.8K ($1.60\times$) & 8.12 & 1.29 & 0.00\% / $-2$ PASS & 83.44~$\mu$J ($-81.0\%$) \\
    \texttt{FW-Ring} (\texttt{-ffast-math} / \texttt{FMA})$^\flat$ & 10,240 (12,652) & 155.65 / 59.13 (PSRAM) & 207.5K ($1.98\times$) & 6.53 & 1.04 & 61.05\% / 0 DEL & -- \\
    \texttt{INT8-Scalar} (\texttt{-O3} strict, ring) & \textbf{0} (2,560 ext.) & 52.17 / \textbf{22.74} (SRAM) & 229.0K ($1.80\times$) & 7.21 & 1.15 & 99.97\% ($r=0.9994$) & -- \\
    \textbf{\texttt{INT8-SIMD} (\texttt{\_\_SMLAD}, ring)} & \textbf{0} (SRAM res.) & \textbf{52.17 / 22.74} (SRAM) & \textbf{99.6K ($4.13\times$)} & \textbf{3.13} & \textbf{0.50} & \textbf{99.97\%} (64 \texttt{smlad}) & \textbf{24.89~$\mu$J ($-70.2\%$)} \\
    \bottomrule
  \end{tabularx}\\[1pt]
  \begin{tabularx}{\textwidth}{@{}>{\raggedright\arraybackslash}Xccccccc@{}}
    \toprule
    \multicolumn{8}{@{}l}{\textbf{Part B: Three Physical BK7258 Units $\times$ Two Enclosures Stage~A Live Telemetry Stratified by AP Load (20~ms Packets, 50~pkt/s, 3.032~h Total)}} \\
    \textbf{Live Build (Unit / Shell / AP Load)} & \textbf{20~ms Pkts} & \textbf{Dur.\ (m)} & \textbf{Wall (ms)} & \textbf{RTF} & \textbf{over20 / Max} & \textbf{Ovf / Wk} & \textbf{Stratified Bound \& Notes} \\
    \midrule
    \texttt{FW-Base} (Unit~G1, $\varnothing$140, heavy AP) & 106,972 & 35.66 & 22.48 & 1.124 & -- / -- & 138 / 1 & Heavy base $\lambda=0.0645$/s; 259 bus clips \\
    \texttt{FW-Ring} Stby / Act (Unit~G1, $\varnothing$140, heavy) & 3,028 / 15,938 & 1.01 / 5.31 & 18.25 / 21.06 & 0.913 / 1.053 & 9.61 / 23.66\% (168) & 19 / 6$^\ddagger$ & Full 56.56~m (169,674 pkts): 0 stby, 19 act \\
    \midrule
    \texttt{FW-Decoupled} Heavy (Unit~G1, $\varnothing$140, 1 boot) & 1,489$^\S$ & 0.50$^\S$ & 18.40$^\S$ & 0.920$^\S$ & 11.93\% / 40 & 0 / 0 & Heavy AP: $P=0.147$ vs.\ base $\lambda$; 0 clips \\
    \textbf{\texttt{FW-Decoupled} Light (Unit~B2 max, $\varnothing$100)} & \textbf{287,884} & \textbf{95.96} & \textbf{14.60} & \textbf{0.730} & 0.65\% / 26 & \textbf{0} / 1 & 93.84~m 0-FA stby + 5 turns; $<1.88$~ovf/h \\
    \textbf{\texttt{FW-Decoupled} Light (Unit~A max, $\varnothing$100)} & \textbf{61,833} & \textbf{20.61} & \textbf{13.93} & \textbf{0.696} & \textbf{0.01\%}$^\P$ / 29 & \textbf{0} / 6$^\P$ & \texttt{VSYS}$\ge 4{,}410$~mV (pa=1); 5+1 trace wk \\
    \texttt{FW-Decoupled} Light (Other 21 boots, A/B2) & 194,529 & 64.84 & 14.24 & 0.712 & 0.30\% / 55 & 0 / 15$^\P$ & 18 timed + 3 no-timing B2; 14+1 trace wk \\
    \textbf{Light AP Subtotal (Units~A/B2, 23 boots)} & \textbf{544,246} & \textbf{181.42} & \textbf{14.40} & \textbf{0.720} & \textbf{0.46\%} / 55 & \textbf{0} / \textbf{22} & 3.024~h; Rule-of-Three \textbf{$<1.00$~ovf/h} \\
    \textbf{All 3 Units Total (24 Decoupled boots)} & \textbf{545,735} & \textbf{181.91}$^\parallel$ & \textbf{14.41} & \textbf{0.720} & \textbf{0.49\%} / 55 & \textbf{0} / \textbf{22}$^\parallel$ & 3.032~h; \textbf{2.355~h 0-FA}; \textbf{29} KWS136 wk \\
    \bottomrule
  \end{tabularx}\\[1pt]
  \parbox{\textwidth}{\scriptsize Part~A: \texttt{arm-none-eabi-gcc 10.3.1}, \texttt{mps2-an505}. $^\ast$QEMU instruction-derived estimate under $\mathrm{CPI}=1.2$ at 480~MHz across two 10~ms hops/20~ms packet (\texttt{INT8-SIMD}: $2\times 99.6\text{K}\times 1.2/480\text{ MHz}=0.498\text{ ms}$, 3.13~c/M; $\mathrm{CPI}=1.0$: 0.415~ms, 2.61~c/M); 52.17~KiB weights in XIP Flash; 0~B/fr is KWS state-cache PSRAM (SRAM $22.74\le 53.69$~KiB). $^\flat$\texttt{-ffp-contract=fast}: 220.2K, 6.93~c/M, 61.44\% drift (79~ULP), $-2$ PASS. $^\dagger$Datasheet-grounded dynamic proxy (50/42~mW; $-69.1$ to $-73.0\%$ across 25--75~mW; not ammeter). Part~B counts 20~ms audio packets (50~pkt/s, two 100~Hz KWS frames/pkt). $^\ddagger$Full 56.56~m G1 boot: 19~ovf, 6~wk. $^\S$G1 steady: 1,153 pkts (0.384~m, 17.993~ms, $\RTF=0.900$, 8.85\%); cum.\ 1,489 pkts (0.496~m, 18.400~ms). $^\P$Unit~A \texttt{over20} $=4/61{,}829$ (0.0065\%); +2 trace wakes. $^\parallel$Unrounded sum $181.415+0.496=181.912$~min (0.01~m display rounding vs.\ $181.42+0.50$); 29 live \texttt{KWS136} wakes $=22+1+6$.}
\end{table*}

\begin{figure*}[!t]
  \centering
  \includegraphics[width=0.53\textwidth]{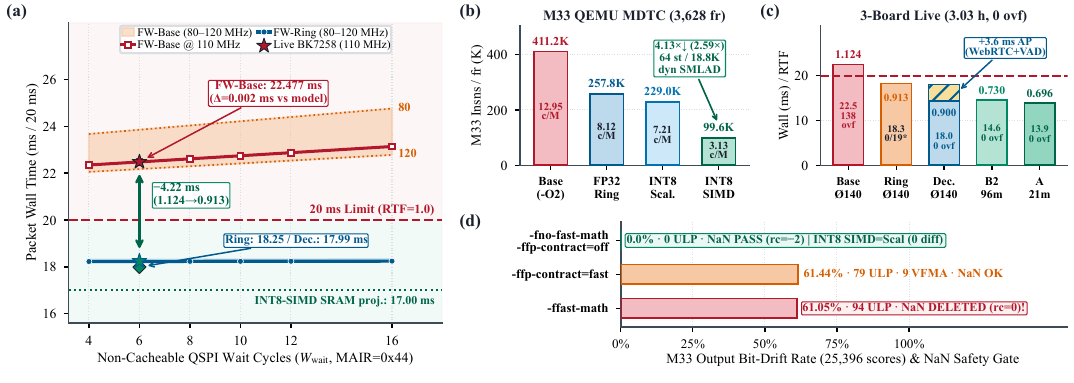}
  \caption{PSRAM model, M33 SIMD, live telemetry, and parity. (a) 2D QSPI sweep matching Unit~G1 within 0.002~ms plus projected \texttt{INT8-SIMD} SRAM line: $17.993-(1.289-0.498)-0.207=16.995$~ms (17.00~ms). (b) M33 QEMU 3,628-fr MDTC ($4.13\times\downarrow$, 99.6K insns/fr, 3.13~c/M est.). (c) Three-board live wall time (3.024~h light + 0.50~m heavy AP, 0 ovf). (d) Compiler drift and NaN guard.}
  \label{fig:psram}
\end{figure*}

\emph{Cortex-M33 \texttt{\_\_SMLAD} INT8 SIMD and SRAM Residency:} C11 instrumentation verified~\eqref{eq:psram_bytes} (Table~\ref{tab:mcu_live} Part~A, Fig.~\ref{fig:ring}(b)), cutting PSRAM traffic $10.00\times$ ring, $14.70\times$ state ($39.00\times$ at $d=16$), and $34.03\times$ pipeline. On M33 QEMU (3,628 100~Hz frames; Fig.~\ref{fig:psram}(b)), \texttt{int8\_simd\_smlad} ran in \textbf{99.6K insns/fr} ($4.13\times$ vs.\ \texttt{FW-Base}, $2.59\times$ vs.\ \texttt{fp32\_ring}, $2.30\times$ vs.\ scalar INT8), giving QEMU-derived $\mathrm{CPI}=1.2$ estimates of \textbf{3.13~c/M} (2.61 at $\mathrm{CPI}=1.0$) and \textbf{0.50~ms/20~ms} (0.498~ms, 2.49\% duty), with 64 static / 18,800 dynamic \texttt{smlad}/fr (98.66\% MACs), 106 \texttt{sxtb16}, 19 \texttt{smmulr}, 0 FP ops, and 0/25,396 scalar diffs. Zero-flip parity in~\eqref{eq:joint} held for FP32 rings (0.00\% drift, NaN \texttt{rc=-2}), while INT8 PTQ hit 99.97\% agreement ($r=0.9994$) and 3-seed QAT had zero drop. Packing 22.74~KiB into 53.69~KiB SRAM ($+30.95$~KiB margin; 52.17~KiB Flash weights) cut state PSRAM to \textbf{0~B/fr}, saving 0.791~ms compute plus 0.207~ms PSRAM stall ($0.998$~ms total) to project $17.993-(1.289-0.498)-0.207=\mathbf{16.995}$~ms (\textbf{17.00~ms}, $\RTF=0.850$, $-5.54\%$ duty; Fig.~\ref{fig:psram}(a)) and lower the datasheet dynamic proxy 69.1--73.0\% (57.5--65.2\% under $\pm 10\%$ sensitivity; Table~S-V). Conversely, \texttt{-ffp-contract=fast} drifted 61.44\% and \texttt{-ffast-math} deleted \texttt{isfinite()} (\texttt{rc=0}; Fig.~\ref{fig:psram}(d)).

\emph{Stratified Three-Board Live Telemetry and Cross-Board AP Load:} Auditing 67 UART logs (24 \texttt{FW-Decoupled} boots; Table~\ref{tab:mcu_live} Part~B, Fig.~\ref{fig:psram}(c), Table~S-III) stratified heavy WebRTC+Silero runs (Unit~G1, $\varnothing$140~mm) from light Speex+RNN-VAD runs (Units~A/B2, $\varnothing$100~mm). On Unit~G1, \texttt{FW-Ring} matched~\eqref{eq:amdahl} within 0.002--0.020~ms at 110~MHz ($W_{\text{wait}}=6$, standby 18.25~ms) yet overflowed during unexcluded dialogue (21.06~ms, $+14$ active / 19 total ovf), whereas \texttt{FW-Decoupled} held 17.993~ms steady ($\RTF=0.900$, 0 ovf, $P=0.147$). Across 23 light-AP boots on Units~A/B2, \texttt{FW-Decoupled} logged \textbf{544,246 20~ms packets (3.024~h)} at 14.40~ms ($\RTF=0.720$) with \textbf{0 overflows} ($<1.00$~ovf/h) and 2.355~h 0-FA standby, totaling \textbf{29} live \texttt{KWS136} wakes (tone-cue median 633~ms, 573--710~ms, $n=13$). Heavy Unit~G1 vs.\ light Units~A/B2 reflected a $+3.40\text{--}4.07$~ms ($+3.60$~ms pooled) cross-board AP-load association. Unit~A SAR-ADC logs ($n=205$) verified PA-active stability (\texttt{pa=1} min \texttt{VSYS} $=4{,}410$~mV, \texttt{VBAT} 3,692--4,198~mV, 0 brownouts; MATLAB 18-case bound 5.32~h nominal, 3.29--6.74~h).

\subsection{Front-End Coupling, OOS Falsification, and Stage~B Waterfall}\label{sec:res_frontend}

\begin{table*}[!t]
  \centering
  \caption{Front-End Coupling (48-Spk 95\% CIs, Three Reset Regimes) and Stage~B M33 QEMU OOS / Waterfall}
  \label{tab:frontend}
  \scriptsize
  \setlength{\tabcolsep}{1.75pt}
  \renewcommand{\arraystretch}{0.82}
  \begin{tabularx}{\textwidth}{@{}>{\raggedright\arraybackslash}Xcccccc>{\raggedright\arraybackslash}p{3.45cm}@{}}
    \toprule
    \multicolumn{8}{@{}l}{\textbf{Part A: Controlled Front-End Ablation on \texttt{Distill-136} C Lib + WebRTC APM~2.1 + Silero VAD (48 Speakers DEV-288; 9 Echo Clips, 43.55~s)}} \\
    \textbf{Config} & \textbf{DEV-288 Warm (\% [48-Spk CI])} & \textbf{2nd-Utt} & \textbf{\texttt{Field-U2}} & \textbf{\texttt{Quiet} 3--7k} & \textbf{Rail Clip (DEV/Ph.)} & \textbf{SO762} & \textbf{9-Clip ERLE (R0/R1/R2, dB) \& VAD} \\
    \midrule
    \texttt{C0} Raw MIC & 97.22 [94.79, 99.31] & 95.14\% & 0.2984 & 0.00~dB & 0.00\% / 0/20 & 1.80 & 0.00 / -- / 0.00; 8/9 (545 win) \\
    \texttt{C2} HPF+NS & 94.79 [90.97, 97.92] & 92.36\% & \textbf{0.0714} & \textbf{$-7.79$~dB} & 0.69\% / 0/20 & 0.90 & 0.31 / -- / 0.11; \textbf{9/9} (581 win) \\
    \texttt{C3} HPF+AECM4 & 97.22 [94.79, 99.31] & 95.14\% & 0.2800 & $-0.07$~dB & 0.00\% / 0/20 & 1.35 & 23.48 / -- / 15.69; 0/9 (10 win) \\
    \texttt{C4} Legacy (\texttt{FW-Base}) & 93.75 [90.97, 96.18] & 93.75\% & 0.0991 & $+7.60^\ast$~dB & \textbf{57.64\% / 20/20} & 1.80 & 15.31 / -- / \textbf{1.45}; 0/9 (10; 32,768 pk) \\
    \textbf{\texttt{C5} Proposed} & \textbf{96.88}$^\ddagger$ [94.44, 98.96] & \textbf{94.79\%}$^\ddagger$ & \textbf{0.2984} & \textbf{0.00~dB} & \textbf{0.00\% / 0/20} & \textbf{1.35} & \textbf{32.96 / 32.93 / 20.43}; \textbf{0/9} (1/3 win) \\
    \bottomrule
  \end{tabularx}\\[1pt]
  \begin{tabularx}{\textwidth}{@{}>{\raggedright\arraybackslash}Xcccc>{\raggedright\arraybackslash}p{5.10cm}@{}}
    \toprule
    \multicolumn{6}{@{}l}{\textbf{Part B: Out-of-Sample Linear Falsification, Bit-Exact Cortex-M33 QEMU $-8.84$~dB Waterfall, 1-Line Fix, and 7-Scenario Pre-OTA Gate}} \\
    \textbf{Stage~B System / Waterfall Step (M33 QEMU)} & \textbf{\texttt{Shell-Echo} ERLE} & \textbf{$\Delta$ Step} & \textbf{Shell VAD} & \textbf{\texttt{DoubleTalk-A}} & \textbf{OOS Verification, Root Cause, \& 7-Scenario Gate} \\
    \midrule
    Welch LTI Est.~\eqref{eq:fir_bound} / In-Sample 512t & 6.42 / 6.63~dB & -- & -- & -- & $\bar{\gamma}^2_{\text{eff}}=0.772$; In-sample $+2.23$~dB finite-window overfit \\
    OOS 50/50 \& 5-Fold CV FIR (256 / 512t) & \textbf{4.49 / 4.40~dB} & -- & -- & -- & 5-Fold CV \textbf{4.81 / 4.70}~dB; Wiener 3.65--4.08~dB (all $<6.42$~dB) \\
    \texttt{FW-Speex} (40~ms MDF Lin.\ / Total) & 4.68 / 10.77~dB & -- & 37/300 & 11.45~dB (0) & 2$\times$NL: Lin.\ 4.56 / Tot.\ 10.36~dB (56/300 VAD); outRMS 455.3 \\
    Step~1a--4: AECM4+HPF+NS+Bnd.\ AGC2 (Cold) & \textbf{48.02~dB} & -- & \textbf{0/300} & \textbf{23.90~dB (40/40)} & Pure 34.13, +HPF/NS 49.87, +AGC2 48.02; SPSC/PreEmph/Grd \textbf{0.00} \\
    Step~5: S2$\to$S3$\to$S4 E2E (No AGC2 Reset) & 39.18~dB & \textbf{$-8.84$~dB} & 0/300 & 21.62~dB (41/41) & 569/600 echo fr bit-exact (\textbf{51.74~dB}); 31/600 low-ref fr $+15$~dB \\
    \textbf{Step~5-Fix: 1-Line AGC2 Reset + 7-Scen.} & \textbf{48.02~dB} & \textbf{$+8.84$~dB} & \textbf{0/300} & \textbf{23.90~dB (40/40)} & \textbf{0.00~dB res.}; 2$\times$NL 38.28 (0/300), \texttt{Child} 267/0, \texttt{Dlg} 0/107, 0/18 \\
    \bottomrule
  \end{tabularx}\\[1pt]
  \parbox{\textwidth}{\scriptsize \texttt{C1} (HPF) matches \texttt{C0} (97.22\%/95.49\%, 0.69\% clip, 8/9 VAD). $^\ast$\texttt{Quiet-Wake} $+15.4$~dB AGC2 + harmonics lift 3--7~kHz $+7.60$~dB (vs.\ $-0.84$~dB \texttt{Clip-NS}). $^\ddagger$Uniform 0.50 \texttt{C5} matches \texttt{C0}; deployed \texttt{C5} beats \texttt{C4} $+3.12$~pp $[+1.39, +4.86]$ (48-spk Wilcoxon $p=0.0027$, clip-level unclipped McNemar $p=2.14\times 10^{-50}$). Regimes: \texttt{R0} cold (32.96), \texttt{R1} 10~s + reset (32.93, 8/9 equal \texttt{R0}, 0/9 trig), \texttt{R2} no-reset (20.43~dB; Table~S-VIII). Part~B \texttt{FW-Speex} total is 10.77~dB (10.8~dB rounded).}
\end{table*}

\begin{figure*}[!t]
  \centering
  \includegraphics[width=0.51\textwidth]{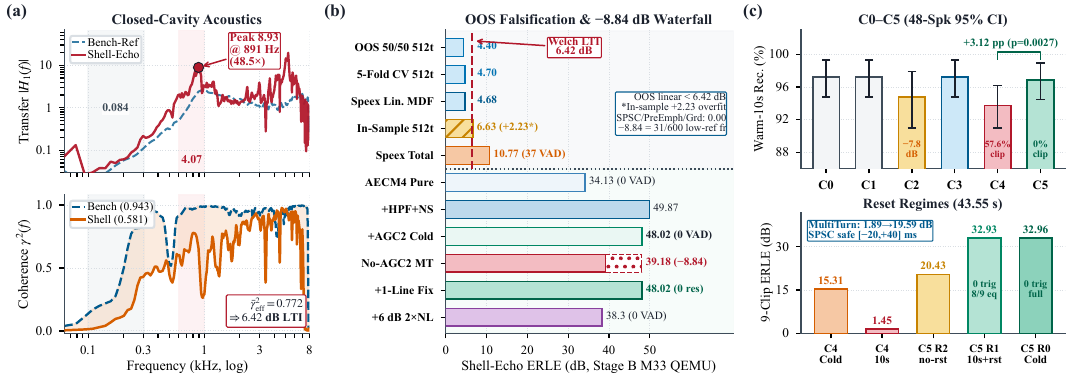}
  \caption{Closed-cavity acoustics, OOS falsification, Stage~B waterfall, and front-end coupling. (a) Welch $|H_1(f)|$ (peak 8.93 at 890.6~Hz) and $\gamma^2(f)$ ($\bar{\gamma}^2_{\text{eff}}=0.772 \Rightarrow 6.42$~dB LTI bound). (b) OOS 50/50 (4.49/4.40~dB), 5-fold CV (4.81/4.70~dB), and Speex MDF (4.68~dB) fall $<6.42$~dB; M33 waterfall recovers 39.18$\to$48.02~dB (0.00~dB res.) via 1-line AGC2 reset. (c) \texttt{C0}--\texttt{C5} CIs and reset regimes.}
  \label{fig:frontend}
\end{figure*}

\emph{Front-End Coupling and Three-Regime Reset:} Controlled ablations (Table~\ref{tab:frontend} Part~A, Fig.~\ref{fig:frontend}(c)) isolated NS fricative erasure (\texttt{C2}: $-7.79$~dB in 3--7~kHz, $-76.1\%$ on \texttt{Field-U2}, 9/9 self-VAD) and unbounded AGC2 creep (\texttt{C4}: 57.64\% DEV and 20/20 phone clipping after 10~s $-61.3$~dBFS idle, dropping 9-clip ERLE to 1.45~dB). Across 48 DEV-288 speakers, \texttt{C5} beat \texttt{C4} $+3.12$~pp (Wilcoxon $p=0.0027$, clip McNemar $p=0.0039$), eliminated clipping ($42.36\%\to 100.00\%$, $p=2.14\times 10^{-50}$), and reconciled all 9-clip reset regimes (\texttt{R0} 32.96, \texttt{R1} 32.93 with 8/9 equal \texttt{R0}, \texttt{R2} 20.43~dB; Table~S-VIII).

\emph{OOS Falsification, Zero-Residual Waterfall, and Seven-Scenario Gate:} Zero-leakage OOS tests (guard $\ge L+\text{pre}$; Table~\ref{tab:frontend} Part~B, Fig.~\ref{fig:frontend}(b), Table~S-IX) resolved the 6.63 vs.\ 6.42~dB Welch~\eqref{eq:fir_bound} gap: pre-padded 256/512-tap FIR fell to \textbf{4.49/4.40~dB} (50/50 OOS; 4.03~dB unpadded $L=512$, 4.13~dB pre-padded $L=1024$) and \textbf{4.81/4.70~dB} 5-fold CV ($+2.23$~dB in-sample overfit; matching OOS drops on \texttt{MultiTurn-Echo} 7.77$\to$0.65~dB and \texttt{Bench-Ref} 17.01$\to$9.76~dB; Wiener 3.65--4.08~dB, frozen RLS 5.50--5.80~dB, and Speex MDF 4.68~dB all stayed $<6.42$~dB, while fast NLMS diverged on \texttt{DoubleTalk-A}). Linking production ARM objects into M33 QEMU attributed the 48.02$\to$39.18~dB ($-8.8402$~dB) drop with \textbf{0.0000~dB residual}: SPSC, Path~A pre-emphasis, and \texttt{barge\_guard} added 0.0000~dB, whereas omitting \texttt{GainController2} from \texttt{rc6\_apm\_reset\_echo()} let prior S2 speech push AGC2 to 15.0~dB across 31 pause frames ($+11.0$~dB, $12.57\times$ squared energy, 569/600 echo frames bit-identical at 51.74~dB). One-line \texttt{GainController2} reset restored \textbf{48.0216~dB} and \textbf{23.8964~dB} (40/40) bit-exactly. Stage~B passed all 7 scenarios and 4 pre-OTA gates (8/8 C suites \texttt{-Werror}, 185.8~KB heap): \texttt{Shell-Echo-2xNL} 38.28~dB (0/300), internal bench \texttt{Child-Reply} 267 child frames (0 reply VAD), \texttt{Wake-Tail} 0/210, \texttt{Live-Dlg-1/2} 0/107 and 0/18, S1 7/7 wakes (0 FA), and \texttt{MultiTurn-Echo} 19.59/19.78/17.48~dB (0.00~dB vs.\ Host APM~2.1, $[-20,+40]$~ms SPSC plateau).

%% file: sections/sec7_discussion.tex
\section{Discussion, Reproducibility, and Scope Boundaries}\label{sec:discussion}

\subsection{Cross-Layer Causal Mechanisms}\label{sec:disc_mechanisms}

\emph{Temporal Plateaus vs.\ Spikes:} Causal smoothing (\texttt{MA(7)}/\texttt{MA(10)}) improved \texttt{M3} while hurting \texttt{M0} (46.99\%$\to$52.18\%/57.48\%) because hard max-pooling~\eqref{eq:lhard} trains single-frame spikes that averaging dilutes, whereas block-max binary KL~\eqref{eq:blockmax}--\eqref{eq:kd_total} spreads soft mass across 80~ms plateaus whose SNR rises under averaging while glitches attenuate, letting 100~Hz \texttt{M3-INT8-QAT} (17.44\% per-kw) beat the smoothed 583.3K teacher (20.88\%) at $13.6\times$ fewer parameters.

\emph{1D Ring SRAM Transition vs.\ Joint Frontier:} Quantizing $e=4\to 1$~B cuts \texttt{ARCH127} context $4.07\times$ (47.82$\to$11.76~KiB), dropping KWS+MFCC+SPSC RAM from 59.13~KiB ($>53.69$~KiB free SRAM) to 22.74~KiB ($+30.95$~KiB margin; 52.17~KiB Flash weights, 0~B/fr state PSRAM). By contrast, 2D \texttt{DS-CNN-Causal-40K}~\cite{zhang2017helloedge} overflows SRAM (79.45~KiB) at $21.02\times$ MAC/s, whereas \texttt{BC-ResNet-Causal-40K}~\cite{kim2021bcresnet} fits SRAM (7.22~KiB) at $5.43\times$ compute (20.80 vs.\ 3.83~MMAC/s). \texttt{ARCH127-INT8} sits on the joint SRAM-resident, low-compute frontier, with Eqs.~\eqref{eq:psram_bytes}--\eqref{eq:amdahl} offering analytical projections for STM32H7, ESP32-S3, and i.MX~RT alongside~\cite{lai2018cmsisnn,david2021tflm,zheng2023streamnet,cioflan2026iotj}.

\emph{Single-Core Preemption and Amdahl Scaling:} M33 QEMU estimates 1.29~ms (FP32) and 0.50~ms (INT8 SIMD, $\mathrm{CPI}=1.2$) per 20~ms packet, while live BK7258 wall time sat at 13.93--17.99~ms from RTOS, Wi-Fi/BLE, and AP load ($T_{\text{sys}}$ in~\eqref{eq:amdahl}; heavy Unit~G1 vs.\ light Units~A/B2 reflects a $+3.40\text{--}4.07$~ms cross-board AP-load association; disabling mutual exclusion added $+2.81$~ms, $+14$ ovf). Under Amdahl's law, \texttt{INT8-SIMD} saves 0.791~ms compute plus 0.207~ms PSRAM stall ($17.993-(1.289-0.498)-0.207=16.995$~ms, 5.54\% duty cut); on wake coprocessors its 69.1--73.0\% datasheet proxy implies direct standby savings.

\emph{Stateful AGC2 Carry-Over and Acoustic Bounds:} Omitting \texttt{GainController2} from \texttt{rc6\_apm\_reset\_echo()} caused the $-8.84$~dB Stage~B offset and 40/40$\to$41/41 shift via 31 pause frames inheriting 15.0~dB gain from prior S2 speech, whereas silent standby (\texttt{R1}, below AGC2's $-52$~dBFS gate) held 32.93~dB. Static 891~Hz notch EQ cannot replace nonlinear AECM4~\cite{iwamoto2022artifacts}, and neural iAEC~\cite{cornell2023iaec} exceeds M33 budgets. Residual misses on \texttt{Field-U2} and \texttt{Kokoro} head~2 (3/69) motivate \texttt{tanh} soft-limiting and muffled-speech augmentation.

\subsection{Open Artifact Kit}\label{sec:disc_repro}

\texttt{repro\_kit/verify\_all.py} passes 5/5 checks in 3.71~s (\texttt{SMOKE\_TEST\_LOG.txt}): C11 byte audit ($10.00\times$/$14.70\times$/$34.03\times$, 0-ULP), live M33 $32\times 32$ \texttt{\_\_SMLAD} QEMU kernel + 22.74$\le$53.69~KiB SRAM proof (distinct from full 16-block 3,628-fr ELF reproduction via \texttt{run\_u2\_m33\_simd.py}), Welch~\eqref{eq:fir_bound}, 10,000-fr Lemma~\ref{thm:causal}, and 12/12 SHA-256 checks across 8/8 locked JSONs and 4/4 Stage~B gates (0 NaN/Inf; Table~S-X). Track~2 enforces sealed holdouts (\texttt{personal\_audio\_used=false}, 1,749 \texttt{TEST} clips).

\subsection{Limitations, Integration Blueprint, and Scope Boundaries}\label{sec:disc_limits}

Four boundaries frame this study. First, Stage~A live silicon (Units~A/B2: 23 light-AP boots, 3.024~h, $<1.00$~ovf/h; Unit~G1: 1,153 steady / 1,489 cum.\ heavy-AP 20~ms packets, $P=0.147$) and Stage~B M33 QEMU (INT8 SIMD, AECM4, 5,212~B SPSC, floor guard, AGC2 reset across 7 scenarios and 4 gates) were validated separately. Merging both into one BK7258 binary follows a three-part blueprint: (a) 22.74~KiB static SRAM (12,040~B INT8 ring + 496~B scratch + 5,536~B MFCC + 5,212~B SPSC, $+30.95$~KiB margin; 52.17~KiB Flash weights); (b) DMA ISR filling SPSC above Path~B APM/VAD outside S1 mutual exclusion; and (c) atomic dual-state reset in \texttt{rc6\_apm\_reset\_echo()} clearing \texttt{WebRtcAecm}, HPF, NS, \texttt{ref\_hold\_frames}, and \texttt{GainController2} before S2/S3/S4. Second, because Stage~B double-talk captures (\texttt{DoubleTalk-A/B}, \texttt{barge-lane0-MIC.wav}) are physical-room over-the-air mixtures (\texttt{MIC}, \texttt{REF}, native APM output) lacking a separated, clock-aligned clean near-end microphone reference, near-end preservation is evaluated via ERLE and 40/40 RNN-VAD admission; intrusive PESQ/STOI scoring requires future controlled synthetic or anechoic double-talk recordings alongside unified silicon. Third, electrical evidence spans SAR-ADC rails (\texttt{pa=1} min 4,410~mV), BQ24073/MATLAB bounds (5.32~h), and datasheet proxies; inline ammeter mW/mJ metering and same-board AP crossover remain future bench work. Fourth, silicon covers BK7258 in two shells (STM32H7/ESP32-S3/i.MX~RT are analytical~\eqref{eq:psram_bytes}--\eqref{eq:amdahl} projections), Track~2 pairs synthetic positives with 354 humans (Kokoro $\text{ICC}=0.245$), and earlier remote checkpoints are unreachable while folded C weights and locked diagnostics remain SHA-256 verified.

%% file: sections/sec8_conclusion.tex
\section{Conclusion}\label{sec:conclusion}

Streaming KWS and barge-in on a non-NPU MCU with non-cacheable PSRAM inside a sealed shell form a coupled system where isolated tuning fails. Across GSC~v2, 354 speakers, three BK7258 boards (3.032~h 0-ovf), and M33 QEMU, we established three cross-layer invariants.

First, completion supervision and causal 8-frame block-max KD bridge an 8:1 rate gap without lookahead (Lemma~\ref{thm:causal}) while curbing teacher FAs via negative clamping: 100~Hz \texttt{ARCH127-INT8-QAT} (3.83~MMAC/s, 11.75~KiB cache) reaches 94.27\% Official~11K and 94.72\% GSC-12 accuracy, \textbf{17.44\%} per-kw FRR@1.0~FA/h/kw under \texttt{MA(7)} (40.03\% at 10-head 0.10~FA/h/kw), and 1.57~FA/h across 354 speakers ($p=3.11\times 10^{-15}$). Second, bitmasked rings cut PSRAM traffic $10.00\times$--$34.03\times$, and \texttt{\_\_SMLAD} INT8 SIMD cuts M33 inference $4.13\times$ (99.6K insns/fr; 3.13~c/M, 0.50~ms/20~ms est., $\mathrm{CPI}=1.2$) in 22.74~KiB SRAM (0~B/fr state PSRAM; Flash weights), with 0-ovf live runs across 23 light-AP boots (3.024~h, $<1.00$~ovf/h, $\RTF=0.696\text{--}0.730$) and heavy-AP Unit~G1 ($\RTF=0.900$, $P=0.147$; 29 wakes). Third, OOS falsification ($4.40\text{--}4.81<6.42$~dB), dual-path decoupling ($+3.12$~pp recall, 0\% clipping), and Stage~B attribution (48.02~dB, 40/40 barge-in via 1-line AGC2 reset) yield a reproducible blueprint (analytical~\eqref{eq:psram_bytes}--\eqref{eq:amdahl} projections for STM32H7/ESP32-S3/i.MX~RT). Future work will flash the unified Stage~A+B binary, add ammeter metering and controlled-reference PESQ/STOI, and port across SoCs.